\documentclass[12pt,onecolumn]{article}
\usepackage{epsfig,rotating,setspace,latexsym,amsmath,epsf,amssymb,amsfonts,bm,theorem,subcaption,epstopdf,graphicx,cite,authblk,algorithm,algpseudocode,setspace,color,dsfont,appendix}
\usepackage[T1]{fontenc}

\newtheorem{theorem}{Theorem}

\newtheorem{lemma}{Lemma}
\newtheorem{prop}{Proposition}
\newtheorem{corollary}{Corollary}
\newtheorem{exmp}{Example}

\newenvironment{Proof}[1][]{\medskip\par\noindent\textbf{Proof\if\relax\detokenize{#1}\relax\else\ of #1\fi:\,}}{\hfill$\blacksquare$\par}

\allowdisplaybreaks

\makeatletter
\def\@fnsymbol#1{}
\makeatother

\begin{document}

\title{Simple Message Passing for Bottleneck Assignment: Synchronous and Asynchronous Guarantees via a Boolean Reduction \thanks{Emails: \texttt{stavros@umd.edu, ulukus@umd.edu, aggelos.bletsas@rutgers.edu.}}}

\author[1]{Stavros Mitrolaris}
\author[1]{Sennur Ulukus}
\author[2]{Aggelos Bletsas}

\affil[1]{University of Maryland, College Park, MD, USA}
\affil[2]{Rutgers University, Piscataway, NJ, USA} 

\date{}

\maketitle

\vspace*{-1.0cm}

\begin{abstract}
    In the bottleneck assignment problem (BAP), the goal is to find a perfect matching of a weighted bipartite graph that minimizes the weight of its heaviest edge. The BAP arises in many applications, including assigning robots to spatially distributed tasks to minimize the longest travel time and assigning computing tasks to edge devices to minimize the largest energy expenditure. In such settings, distributed message-passing algorithms, such as belief propagation (BP), are attractive because they rely only on local computation and communication. An existing BP algorithm for the BAP provably finds the optimal matching on complete bipartite graphs, provided this matching is unique. We propose a simpler message-passing algorithm, motivated by a fixed-point property of this BP algorithm. Although the two algorithms are closely related at their fixed points, their message trajectories differ in general, and the computation-tree analysis used for the original algorithm does not apply directly. Instead, we threshold the real-valued messages at the optimal bottleneck value and show that the resulting Boolean variables evolve according to a monotone Boolean system. This reduction is used only for analysis and does not require the nodes to know the optimal bottleneck value. Under the same uniqueness assumption, we show that, on an $n\times n$ bipartite graph, not necessarily complete, the proposed algorithm recovers the optimal matching within $n$ synchronous iterations. Using the same Boolean framework, we further establish correctness under the totally asynchronous model of Bertsekas and Tsitsiklis, allowing arbitrary update times, stale information,  communication delays, and out-of-order message delivery under the standard total-asynchronism assumptions. 
\end{abstract}

\section{Introduction} \label{sec:1}
In many resource allocation problems, the overall performance is determined not by the aggregate cost of an allocation  but by its most costly component. For example, one may wish to assign wireless users to orthogonal communication channels so as to minimize the worst transmission delay; edge-computing tasks to nearby battery-powered devices so as to minimize the largest energy expenditure; or mobile robots to spatially distributed tasks so as to minimize the longest travel time. These problems share the same objective, which is to make the largest individual cost as small as possible. A simple and natural way to model such problems is with a weighted bipartite graph, where the two vertex sets represent the two classes of entities to be paired and each edge weight represents the cost of the corresponding assignment. The goal is then to find a perfect matching whose heaviest edge has the smallest possible weight. This is known in the literature as the bottleneck assignment problem (BAP) \cite{burkard1999linear}.

The BAP has been studied extensively and several efficient polynomial-time algorithms are known in the centralized setting \cite{burkard1999linear}. Our interest here is in iterative message-passing methods, in which neighboring vertices exchange compact arithmetic messages and update them using only local information. Throughout this paper, we use the term belief propagation (BP) broadly, encompassing classical BP \cite{pearl} as well as message-passing algorithms obtained through the generalized distributive law (GDL) framework \cite{aji2000generalized} with different underlying semiring operations. From an operational perspective, BP is attractive because its computations are simple, local, and naturally amenable to distributed and parallel implementations. From a theoretical perspective, although BP is known to be exact on cycle-free graphical models, its convergence and correctness are not guaranteed in general when the graph contains cycles and often require problem-specific analysis. 

Of particular relevance here is the BP algorithm for the BAP developed in \cite{yuan2015belief}. Assuming a complete $n\times n$ bipartite graph and a unique optimal matching, their algorithm identifies the optimal matching within $n$ synchronous iterations. Our starting point is an observation that, at convergence, one of the two message-update equations can be simplified considerably, motivating us to examine whether the original recursions can be replaced by simpler ones. The simplified updates were first proposed in the first author's diploma thesis \cite{stavros2023delay}, where they were supported numerically, without a valid proof of correctness. The difficulty is that the new updates are not merely an algebraic simplification of the original ones and the two algorithms do not, in general, generate the same messages during their iterations. Consequently, the computation-tree arguments used for the original BP algorithm do not apply directly to the proposed updates.

To analyze the new algorithm, we take a different approach. We threshold the real-valued messages at the optimal bottleneck value $W^*$, mapping them to Boolean variables and reducing their dynamics to a simpler monotone Boolean system. The resulting system retains the information needed to distinguish edges of the optimal matching from all other edges. We emphasize that this thresholding is used solely for the purpose of analysis and does not require the vertices to know $W^*$.

The Boolean framework enables us to provide two main correctness guarantees.  Assuming the optimal matching is unique, we show that, on an $n\times n$ bipartite graph, the proposed algorithm recovers the optimal matching after at most $n$ synchronous iterations. Unlike the analysis in \cite{yuan2015belief}, our proof does not require the graph to be complete. Moreover, the proposed message updates are simpler to evaluate. A direct implementation of our messages requires $O(n)$ comparisons per message update, compared with $O(n^2)$ for the original recursions in \cite{yuan2015belief}. However, using the preprocessing idea of \cite{srinivasa2017min}, one can compute all outgoing messages of a vertex with $O(n)$ comparisons per iteration for both sets of updates. Hence, both algorithms require $O(n^3)$ comparisons in total. The advantage of the proposed messages is therefore their simpler computational form rather than an improvement in asymptotic complexity.

Given the relevance of the BAP to distributed resource allocation problems, we study whether the proposed algorithm remains correct when message updates and communication are asynchronous. We establish correctness under the totally asynchronous model of Bertsekas and Tsitsiklis \cite{bertsekas2015parallel}, which allows messages to be updated at arbitrary times using possibly stale information, as well as substantial and unpredictable communication delays and out-of-order message delivery. Under the standard total-asynchronism assumptions, we show that, for any problem instance with a unique optimal matching, the algorithm  recovers the optimal matching after a finite number of update events. Comparable correctness guarantees under asynchronous scheduling are relatively rare in the literature on BP for combinatorial optimization, despite their practical relevance to distributed implementations. 

The main contributions of this work can therefore be summarized as follows:
\begin{itemize}
    \item \textit{Algorithmically}: We propose a new, simpler message-passing algorithm for the BAP, motivated by a fixed-point property of the BP algorithm of \cite{yuan2015belief}. The two algorithms are not equivalent, as their message trajectories differ in general.
    
    \item \textit{Analytically}: We show that the proposed message dynamics admit a Boolean representation, obtained by thresholding at the optimal bottleneck value, which reduces the original real-valued dynamics to a monotone 0-1 valued Boolean system. When the optimal matching is unique, this framework allows us to prove exact recovery within $n$ synchronous iterations on bipartite graphs that need not be complete.

    \item \textit{Operationally}: Through the same Boolean framework, we establish correctness of the proposed algorithm under the totally asynchronous model of \cite{bertsekas2015parallel}.
\end{itemize}

The remainder of this paper is organized as follows. Section~\ref{sec:2} reviews the related work. Section~\ref{sec:3} formulates the BAP, and Section~\ref{sec:4} reviews the original BP algorithm. Section~\ref{sec:5} motivates and presents the proposed updates, while Section~\ref{sec:6} develops their Boolean representation. Sections~\ref{sec:7} and~\ref{sec:8} establish correctness under synchronous and totally asynchronous scheduling, respectively. Section~\ref{sec:9} discusses the role of uniqueness, and Section~\ref{sec:10} concludes the paper.

\textit{Notation}: Throughout the paper, bold lowercase letters denote vectors, and inequalities between vectors are understood elementwise. We write $[n] = \{ 1, \ldots, n\}$ and use $\mathds{1}\{A\}$ for the indicator of a statement $A$. For the bipartite graph $G= (T,S,E)$, we denote by $\vec{E}$ the set of directed edges containing both orientations of every edge in $E$. Since many of our statements apply to both directions along an edge $(t,s)$, with $t \in T$ and $s \in S$, we use $u$ and $v$ for its endpoints without specifying which belongs to each vertex set, and write $u \rightarrow v$ for either direction. For any vertex $u \in T \cup S$, $N(u) =  \{v: \: (u,v) \in E \}$ denotes the set of its neighbors. We use superscripts in parentheses, such as $m_{u \rightarrow v}^{(k)}$, to index synchronous iterations, and arguments in parentheses, such as $m_{u \rightarrow v}(t)$, to index asynchronous update events. We use $\wedge$ and $\vee$ to denote Boolean conjunction (logical and) and Boolean disjunction (logical or), respectively. We adopt the convention that an empty conjunction equals $1$ and an empty disjunction equals $0$. We also adopt the convention that the maximum of an empty set is $-\infty$ and the minimum of an empty set is $+\infty$.

\section{Related Work} \label{sec:2}
A considerable body of work has identified combinatorial optimization problems for which loopy BP is  exact under suitable conditions. Examples include maximum-weight matching~\cite{bayati2008max, cheng2006iterative, ahn2017maximum, park2017convergence}, weighted b-matching~\cite{huang2007loopy, bayati2011belief}, shortest paths \cite{ruozzi2008st, park2017convergence}, min-cost network flow \cite{gamarnik2012belief,park2017convergence }, vertex and edge cover \cite{park2017convergence}. These problems have often been studied using max-product or min-sum BP, with correctness analyses often based on computation-tree arguments \cite{bayati2008max, cheng2006iterative, ahn2017maximum, park2017convergence, huang2007loopy, bayati2011belief, ruozzi2008st, gamarnik2012belief}. A common feature of these problems is that their objective is additive: the cost of a feasible solution is obtained by summing the costs associated with its individual decisions. The BAP differs in this respect since the cost of a matching is not determined by the sum of its edge weights but by the largest among them.

A smaller body of work has considered message-passing algorithms for problems with min-max objectives. In \cite{ravanbakhsh2014min}, the authors develop a general framework for min-max inference on factor graphs by reducing the problem to a sequence of constraint satisfaction problems, which are solved heuristically using perturbed BP \cite{ravanbakhsh2015perturbed}. By utilizing the framework of GDL~\cite{aji2000generalized}, the authors in \cite{srinivasa2017min} instead propose performing inference directly over the $(\min, \: \max, \: \mathbb{R})$ semiring on factor graphs. They derive efficient message updates for a class of high-order factors and use the resulting algorithm to obtain approximate solutions on loopy factor graphs.  Exact correctness guarantees for BP applied to min-max problems appear to be rare. Such guarantees have been established for the weighted min-max flow problem in \cite{dai2024convergence}, as well as for the BAP in \cite{yuan2015belief}. In both \cite{dai2024convergence, yuan2015belief}, the messages correspond to optimal values of min-max problems on computation trees, providing the basis for the correctness analysis. 
In contrast, our correctness analysis does not rely on computation trees. We only use computation trees to establish a fixed-point property of the messages in \cite{yuan2015belief}, which serves to motivate our proposed updates.

To the best of our knowledge, the only prior work establishing correctness of loopy BP for a combinatorial optimization problem under asynchronous scheduling is \cite{bayati2011belief}, for weighted b-matchings. Their asynchronous model allows any subset of messages to be updated at each iteration, assuming that all updated messages are available at their destinations by the next iteration. The totally asynchronous model considered here is more general and does not require global synchronization. The proof techniques are also different. \cite{bayati2011belief} introduces the generalized computation trees, whereas our analysis relies on the totally asynchronous convergence theorem of \cite{bertsekas2015parallel} within the proposed Boolean framework.

Outside the BP literature, distributed approaches to the BAP appear to have emerged only relatively recently, despite the problem's long history. The work in \cite{khoo2023distributed} extends ideas from classical centralized BAP algorithms, such as augmenting path search, to the distributed setting. Their formulation assumes that computation is distributed among agents that are connected through a separate communication graph and share a global clock for synchronous operation. The message-passing framework considered here operates directly on the BAP graph through local scalar message updates. Unlike our analysis, however, their algorithm does not require the optimal assignment to be unique. 

\section{Problem Statement} \label{sec:3}
Let $G = (T,S,E)$ be an undirected bipartite graph with $|T| = |S| = n$, where $T = \{t_1,t_2, \ldots,t_n \}$, $S = \{s_1,s_2, \ldots, s_n \}$, and each edge $e= (t_i, s_j) \in E$ has weight $w(e) = w_{ij} \in \mathbb{R}$. We assume that $G$ contains at least one perfect matching and let $\mathcal{M}$ denote the set of all perfect matchings of $G$.  For a perfect matching $M \in \mathcal{M}$, its cost is determined by its heaviest edge, which we refer to as the bottleneck of $M$ and denote by   
\begin{align}
    W_M = \max_{e \in M} w(e).
\end{align}
We are interested in perfect matchings with the minimum cost (or bottleneck value), and denote the set of such matchings by
\begin{align}
    \mathcal{M}^* = \arg \min_{M \in \mathcal{M}} W_M. 
\end{align}
We refer to any optimal perfect matching $M^* \in \mathcal{M}^*$ as a min-max weight matching (MMWM), and denote by $W^* = W_{M^*}$ the smallest possible bottleneck value.

\begin{exmp}\label{exmp:1}
As a simple example, consider the complete bipartite graph whose edge weights are represented by 
\begin{align*}
    W = \begin{pmatrix} 
        4 & 5 & 5 \\
        2 & 5 & 2 \\
        4 & 3 & 1
    \end{pmatrix}.
\end{align*}
Here, an MMWM is given by $M^* =\{(t_1,s_1),\ (t_2,s_3),\ (t_3,s_2) \}$ with bottleneck value $W^* = \max\{4,2,3\}=4$. It is also easy to verify that every other perfect matching contains an edge of weight $5$ and therefore $M^*$ is the unique MMWM.
\end{exmp}

\section{Belief Propagation for Bottleneck Assignment} \label{sec:4}

We begin by reviewing the BP algorithm proposed in \cite{yuan2015belief}, as it provides the starting point for the message updates developed in this work. 

For every directed edge $u \rightarrow v$ in $G$ and iteration $k$, the algorithm maintains two scalar messages (scalar real numbers), denoted by $\mu_{u \rightarrow v}^{(k)}$ and $\bar{\mu}_{u \rightarrow v}^{ (k)}$. These messages have an exact interpretation in terms of optimal tree matchings on computation trees, as described in Appendix~\ref{app:1}. Informally, it is helpful to view them as local estimates formed from the side of $u$ at iteration $k$. The message $\mu_{u \rightarrow v}^{(k)}$ estimates the smallest bottleneck value achievable when the edge $(u,v)$ is included in the matching, whereas $\bar{\mu}_{u \rightarrow v}^{(k)}$ estimates the smallest bottleneck value achievable when $(u,v)$ is excluded. The messages are initialized as
\begin{align}
    \mu_{u \rightarrow v}^{(0)} = w_{uv}, \quad \bar{\mu}_{u \rightarrow v}^{(0)} = -\infty. 
\end{align}
For every $k \geq 0$, they are updated according to
\begin{align}
    \mu_{u \rightarrow v}^{(k+1)} &= \max \left\{ w_{uv}, \max_{l \in N(u) \setminus \{v\}} \bar{\mu}_{l \rightarrow u}^{ (k)} \right\} \label{eq:mold_},\\
    \bar{\mu}_{u \rightarrow v}^{ (k+1)} &= \min_{l \in N(u) \setminus \{v\}}  \max \left\{ \mu_{l \rightarrow u}^{(k)}, \max_{r \in N(u) \setminus \{l, v\}} \bar{\mu}_{r \rightarrow u}^{(k)} \right\}. \label{eq:mold}
\end{align}

\begin{figure}[h]
        \centering
        \includegraphics[width=\linewidth]{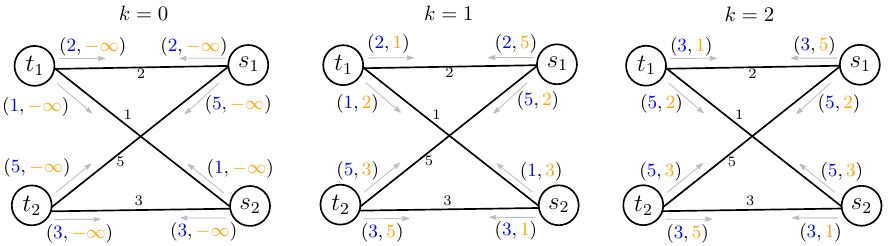}
        \caption{Illustration of message passing on a $2\times 2$ bipartite graph. The three panels show the initialization ($k=0$) and the first two synchronous iterations ($k=1,2$). Black numbers denote edge weights. The unique MMWM is $M^*=\{(t_1,s_1),(t_2,s_2)\}$, with bottleneck value $W^*=3$. Each arrow indicates the direction of transmission of the corresponding pair of messages $(\mu_{u\rightarrow v}^{(k)},\bar{\mu}_{u\rightarrow v}^{(k)})$, shown in blue and orange, respectively.}
        \label{fig:2x2exmp}
\end{figure}

An illustrative example of the message updates on a $2\times 2$ bipartite graph is shown in Fig.~\ref{fig:2x2exmp}. Consider, for instance, the messages sent from $t_1$ to $s_2$. Since the only other neighbor of $t_1$ is $s_1$, the updates in \eqref{eq:mold_} and \eqref{eq:mold} reduce to
\begin{align}
    \mu_{t_1\rightarrow s_2}^{(k+1)}
    = \max\{1,\bar{\mu}_{s_1\rightarrow t_1}^{(k)}\},\quad
    \bar{\mu}_{t_1\rightarrow s_2}^{(k+1)}
    = \mu_{s_1\rightarrow t_1}^{(k)}.
\end{align}
At initialization, the message pair $(\mu_{s_1\rightarrow t_1}^{(0)},\bar{\mu}_{s_1\rightarrow t_1}^{(0)})$ sent from $s_1$ to $t_1$ is $(2,-\infty)$, thus the message pair sent from $t_1$ to $s_2$ at iteration $k=1$ is $(1,2)$. Similarly, since the message pair sent from $s_1$ to $t_1$ at iteration $k=1$ is $(2,5)$, the message pair sent from $t_1$ to $s_2$ at iteration $k=2$ is $(5,2)$.

To obtain a decision for an undirected edge $e =(u,v)$, the messages sent from its two endpoints are combined. Define
\begin{align}
     I_e^{(k)} = \max \left\{ \mu_{u \rightarrow v}^{(k)},\ \mu_{v \rightarrow u}^{(k)}\right\}, \quad
     E_e^{(k)} = \max \left\{ \bar{\mu}_{u \rightarrow v}^{(k)},\ \bar{\mu}_{v \rightarrow u}^{(k)}\right\}.
\end{align}
Here, $I_e^{(k)}$ combines the estimates from the sides of $u$ and $v$ when $e$ is included in the matching, while  $E_e^{(k)}$ combines the corresponding estimates when $e$ is excluded. The algorithm then compares these two values. Define 
\begin{align}
    D_e^{(k)} = I_e^{(k)} - E_e^{(k)}.
\end{align}
If $I_e^{(k)} < E_e^{(k)}$, the smallest bottleneck value currently estimated to be achievable when $e$ is included is lower than the corresponding estimate when $e$ is excluded, and since  the objective is to minimize the bottleneck value, the algorithm declares $e$ selected when $D_e^{(k)} < 0$. Conversely, if $I_e^{(k)} > E_e^{(k)}$, excluding $e$ gives a lower estimated bottleneck value, so the algorithm declares $e$ \emph{not} selected when $D_e^{(k)} > 0$. When the two estimates are equal, i.e., $D_e^{(k)} = 0$, the algorithm makes no decision. 

Consider again the example of Fig.~\ref{fig:2x2exmp} and let $e=(t_1,s_2)$. At iteration $k=1$, the message pairs sent along $e$ in the two directions are $(1,2)$ and $(1,3)$. Hence, $I_e^{(1)}=\max\{1,1\}=1$ and $E_e^{(1)}=\max\{2,3\}=3$, giving $D_e^{(1)}=-2$. Thus, the algorithm declares $e$ selected. At iteration $k=2$, the corresponding message pairs are $(5,2)$ and $(5,3)$, giving $I_e^{(2)}=5$ and $E_e^{(2)}=3$. Therefore, $D_e^{(2)}=2$ and the algorithm declares $e$ not selected. Applying the same decision rule to the remaining edges shows that, at iteration $k=2$, the algorithm selects exactly the edges of the unique MMWM, $M^*=\{(t_1,s_1),(t_2,s_2)\}$.

\begin{algorithm}[t]
\caption{BP of \cite{yuan2015belief} for the BAP}
\label{alg:bp_bap}
    \begin{algorithmic}[1]
    \State Initialize $\mu_{u \rightarrow v}^{(0)}=w_{uv}$ and $\bar{\mu}_{u \rightarrow v}^{(0)}=-\infty$ for every $u \rightarrow v\in\vec{E}$.
    \For{$k=1,2, \ldots, n$}
        \State For every $u \rightarrow v \in \vec{E}$ update messages as follows
        \begin{align*}
            \mu_{u \rightarrow v}^{(k)} &= \max \left\{ w_{uv}, \max_{l \in N(u) \setminus \{v\}} \bar{\mu}_{l \rightarrow u}^{ (k-1)} \right\},\\
            \bar{\mu}_{u \rightarrow v}^{ (k)} &= \min_{l \in N(u) \setminus \{v\}}  \max \left\{ \mu_{l \rightarrow u}^{(k-1)}, \max_{r \in N(u) \setminus \{l, v\}} \bar{\mu}_{r \rightarrow u}^{(k-1)} \right\}.
        \end{align*}
    \EndFor 
    \State For every undirected edge $e \in E$, calculate $D_e^{(n)} = I_e^{(n)} -E_e^{(n)}$ with
    \begin{align*}
         I_e^{(n)} = \max \left\{ \mu_{u \rightarrow v}^{(n)},\ \mu_{v \rightarrow u}^{(n)}\right\},&  \quad
         E_e^{(n)} = \max \left\{ \bar{\mu}_{u \rightarrow v}^{(n)},\ \bar{\mu}_{v \rightarrow u}^{(n)}\right\}.
    \end{align*}
    \State \Return $M = \left\{e \in E: \ D_e^{(n)} <0  \right\}$.
    \end{algorithmic}
\end{algorithm}

It was shown in \cite{yuan2015belief} that, for a complete bipartite graph with a unique MMWM $M^*$, the procedure above identifies exactly the edges of $M^*$ after at most $n$ iterations. The resulting $n$-iteration BP procedure is summarized in Algorithm~\ref{alg:bp_bap}.

In a straightforward implementation, computing the message update of \eqref{eq:mold_} requires $O(n)$ comparisons, whereas the update of \eqref{eq:mold} requires $O(n^2)$ comparisons because of the nested minimization and maximization. Since there are $O(n^2)$ directed edges and $n$ iterations, this gives $O(n^5)$ comparisons in total. However, many of these comparisons are repeated across messages sent by the same vertex. This redundancy can be exploited using the preprocessing idea of \cite[Section~4.1]{srinivasa2017min}. By reusing a constant number of the largest and smallest incoming messages, all  outgoing messages of a vertex can be updated in $O(n)$ comparisons per iteration, reducing the overall complexity to $O(n^3)$. Since this preprocessing affects only the implementation, we omit its details.

\section{Fixed-Point-Inspired Message-Passing Algorithm} \label{sec:5}
In this section, we present a simpler message-passing algorithm for the BAP, motivated by a fixed-point property of the BP recursions reviewed above. We first establish this property and then use it to define a simpler pair of message updates. We then state the algorithm's synchronous correctness guarantee and describe  efficient implementations in different settings. The following proposition shows that, at convergence, the $\bar{\mu}$-messages satisfy a much simpler relation.

\begin{prop}\label{prop:1}
    Suppose that $G$ is a complete bipartite graph with a unique MMWM. For every directed edge $u \rightarrow v$, the message sequences $\big\{\mu_{u \rightarrow v}^{(k)} \big\}$ and $\big\{\bar{\mu}_{u \rightarrow v}^{(k)} \big\}$ generated by \eqref{eq:mold_} and \eqref{eq:mold} converge. Denote their limiting values by $\mu_{u \rightarrow v}^*$ and $\bar{\mu}_{u \rightarrow v}^{*}$, respectively. Then, 
    \begin{align}
        \bar{\mu}_{u \rightarrow v}^{*} = \min_{l \in N(u)\setminus \{v\}} \mu_{l \rightarrow u}^*.\label{eq:limeq}
    \end{align}
\end{prop}

We provide the proof of Proposition~\ref{prop:1} in Appendix~\ref{app:1}, as we need to introduce the computation-tree construction for the proof.

Proposition~\ref{prop:1} shows that, once the original messages have converged, each limiting message $\bar{\mu}_{u \rightarrow v}^*$ can be computed from the $\mu^*$-messages incoming to $u$ using  \eqref{eq:limeq}, rather than through the original recursion of \eqref{eq:mold}. This observation raises the question of whether the involved recursion in \eqref{eq:mold} can be replaced, as an update rule, by the simpler relation of \eqref{eq:limeq}. We study this by defining a new pair of message sequences, denoted by $m_{u \rightarrow v}^{(k)}$ and $\bar{m}_{u \rightarrow v}^{(k)}$, which evolve according to
\begin{align}
    m_{u \rightarrow v}^{(k+1)} & = \max \left\{w_{uv},\ \ \max_{l \in N(u)\setminus \{v\}} \bar{m}^{(k)}_{l \rightarrow u}\right\}, \label{eq:m}\\
    \bar{m}_{u \rightarrow v}^{(k+1)} & = \min_{l \in N(u) \setminus \{v\}} m^{(k)}_{l \rightarrow u}, \label{eq:m'}
\end{align}
with
\begin{align}
    m_{u \rightarrow v}^{(0)} &= w_{uv}, \quad \bar{m}_{u \rightarrow v}^{(0)} = - \infty. \label{eq:init} 
\end{align}

As with the original BP messages, we informally view $m_{u \rightarrow v}^{(k)}$ and $\bar{m}_{u \rightarrow v}^{(k)}$ as local estimates of the smallest bottleneck values achievable when $(u,v)$ is included in or excluded from the matching, respectively. For the message $m_{u \rightarrow v}$, if $u$ is matched to $v$, then the bottleneck value must be at least $w_{uv}$, and every other edge incident to $u$ must be excluded. Therefore,  \eqref{eq:m} takes the maximum of $w_{uv}$ and the incoming estimates associated with excluding those other edges. On the other hand, for the message $\bar{m}_{u \rightarrow v}$, the edge $(u,v)$ is excluded, thus $u$ must be matched to some alternative neighbor $l \in N(u)\setminus \{v\}$. For each $l$, the incoming message $m_{l \rightarrow u}$ gives the current estimate associated with including $(u,l)$. Therefore,  \eqref{eq:m'} takes the minimum over all possible alternatives. 

The decision rule for each edge $e$ is unchanged from the original BP algorithm, with the new messages replacing the original ones. Namely, for $e = (u,v)$, we define the estimated inclusion cost $I_e^{(k)} = \max\{m_{u \rightarrow v}^{(k)}, \: m_{v \rightarrow u}^{(k)}\}$, and the estimated exclusion cost $E_e^{(k)} = \max\{\bar{m}_{u \rightarrow v}^{(k)},\: \bar{m}_{v \rightarrow u}^{(k)}\}$. As before, the edge $e$ is selected whenever $D_e^{(k)} = I_e^{(k)} - E_e^{(k)} <0$. If $D_e^{(k)} > 0$ then the edge is not selected, whereas when $D_e^{(k)} = 0$ the algorithm does not decide. The resulting $n$-iteration procedure is summarized in Algorithm~\ref{alg:2}.

\begin{algorithm}[t]
\caption{Fixed-point-inspired message passing for the BAP}
\label{alg:2}
    \begin{algorithmic}[1]
    \State Initialize $m_{u \rightarrow v}^{(0)}=w_{uv}$ and $\bar{m}_{u \rightarrow v}^{(0)}=-\infty$ for every $u \rightarrow v\in\vec{E}$.
    \For{$k=1,2, \ldots, n$}
        \State For every $u \rightarrow v \in \vec{E}$ update messages as follows
        \begin{align*}
            m_{u \rightarrow v}^{(k)} &= \max \left\{ w_{uv}, \max_{l \in N(u) \setminus \{v\}} \bar{m}_{l \rightarrow u}^{ (k-1)} \right\},\\
            \bar{m}_{u \rightarrow v}^{ (k)} &= \min_{l \in N(u) \setminus \{v\}} m_{l \rightarrow u}^{(k-1)}.
        \end{align*}
    \EndFor 
    \State For every undirected edge $e \in E$, calculate $D_e^{(n)} = I_e^{(n)} -E_e^{(n)}$ with
    \begin{align*}
         I_e^{(n)} = \max \left\{ m_{u \rightarrow v}^{(n)},\ m_{v \rightarrow u}^{(n)}\right\},&  \quad
         E_e^{(n)} = \max \left\{ \bar{m}_{u \rightarrow v}^{(n)},\ \bar{m}_{v \rightarrow u}^{(n)}\right\}.
    \end{align*}
    \State \Return $M = \left\{e \in E: \ D_e^{(n)} <0  \right\}$.
    \end{algorithmic}
\end{algorithm}

The fact that the simpler update equations are satisfied by the limiting BP messages does not imply that using them as update rules preserves the BP message trajectories, nor does the fixed-point property alone guarantee convergence or correctness of the algorithm. The following example shows that the two algorithms can generate different message sequences. Consequently, the proposed messages do not inherit the computation-tree interpretation of the original BP messages, and the correctness analysis of \cite{yuan2015belief} cannot be applied directly.

\begin{exmp}
    Consider again the complete bipartite graph of Example~\ref{exmp:1}, with the same weight matrix. The two algorithms generate the same messages at iterations $k=0$ and $k=1$, but not in iterations $k=2$ and $k=3$. For instance, $\bar{m}_{s_3 \rightarrow t_2}^{(2)} =1$ while $\bar{\mu}_{s_3 \rightarrow t_2}^{(2)} = 4$. Inclusion messages can also differ, e.g., $m_{t_2 \rightarrow s_1}^{(3)} = 3$ and $\mu_{t_2 \rightarrow s_1}^{(3)} = 4$. The proposed algorithm nonetheless identifies the optimal matching within $n=3$ iterations.  
\end{exmp}

The following theorem establishes an $n$-iteration correctness guarantee for the proposed algorithm on bipartite graphs that need not be complete.

\begin{theorem} \label{thm:1}
    Let $G=(T,S,E)$ be a weighted bipartite graph, not necessarily complete, with $|T|=|S|=n$ and a unique MMWM $M^*$. Then, within $n$ synchronous iterations, the proposed algorithm selects exactly the edges of $M^*$.
\end{theorem}

Calculating the updates in \eqref{eq:m} and \eqref{eq:m'} for each directed edge requires $O(n)$ comparisons. There are $O(n^2)$ directed edges and $n$ iterations, thus a direct implementation requires $O(n^4)$ comparisons in total. However, the updates of messages at each vertex share many of the same comparisons, which can be reused through simple preprocessing. For a fixed vertex $u$, the two largest incoming $\bar{m}$-messages and the two smallest $m$-messages can be found using $O(n)$ comparisons. When computing $m_{u \rightarrow v}$ in  \eqref{eq:m}, the inner maximum is obtained from the largest incoming $\bar{m}$-message. If this largest value was sent by $v$, the second-largest value is used instead. Similarly, when computing $\bar{m}_{u \rightarrow v}$ in \eqref{eq:m'}, we use the smallest incoming $m$-message, or the second smallest if the smallest was sent by $v$. After this preprocessing, every outgoing message can be computed using $O(1)$ comparisons, thus all messages sent by $u$ require $O(n)$ comparisons per iteration, rather than $O(n^2)$ when evaluated separately. Since there are $2n$ vertices and $n$ iterations, the resulting implementation requires $O(n^3)$ comparisons in total.

\begin{figure}[t]
    \centering
    \begin{subfigure}[t]{0.48\linewidth}
        \centering
        \includegraphics[width=0.9\linewidth]{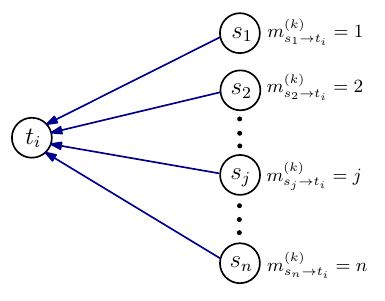}
        \caption{}
    \end{subfigure}\hfill
    \begin{subfigure}[t]{0.48\linewidth}
        \centering
        \includegraphics[width=0.9\linewidth]{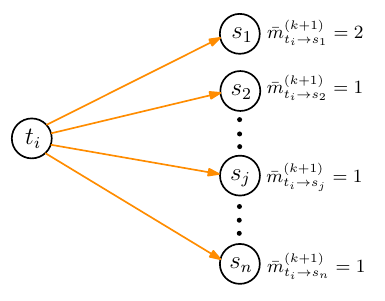}
        \caption{}
    \end{subfigure}
    \caption{An example of efficiently computing outgoing messages from a vertex. (a) Incoming $m$-messages at vertex $t_i$ at iteration $k$. (b) Outgoing $\bar{m}$-messages at iteration $k+1$. The smallest incoming value is used for every recipient except $s_1$, for which the second-smallest value is used.}
    \label{fig:exmp1}
\end{figure}

The following example illustrates how the two smallest incoming $m$-values can be reused to compute all outgoing $\bar{m}$-messages at a vertex. The same idea applies to the outgoing $m$-messages using the two largest incoming $\bar{m}$-values.

\begin{exmp}
    Consider a vertex $t_i$ with neighbors $s_1, \ldots, s_n$. Suppose that at iteration $k$ the incoming messages are $m_{s_j \rightarrow t_i}^{(k)} = j$ for every $j \in [n]$, as shown in Fig.~\ref{fig:exmp1} \textup{(a)}. By \eqref{eq:m'}, each outgoing $\bar{m}$-message is the minimum of the incoming $m$-messages after excluding the message from its recipient. For the message sent to $s_1$, the smallest incoming value, $1$, is excluded, hence, we use the second-smallest value, $2$. For every other recipient, the value $1$ remains available, giving the outgoing messages shown in Fig.~\ref{fig:exmp1} \textup{(b)}. Thus, after $O(n)$ comparisons to identify the two smallest incoming values and their associated neighbors, each outgoing $\bar{m}$-message is obtained by selecting one of these two values. Consequently, all outgoing messages of a vertex can be computed using $O(n)$ comparisons per iteration.
\end{exmp}

The same structure is also useful in a broadcast communication model. Rather than sending a different message to each neighbor, a vertex can broadcast the two largest incoming $\bar{m}$-messages, the two smallest incoming $m$-messages, and the identities of the neighbors associated with those messages. Each neighbor can then reconstruct the messages intended for it using its incident edge weight. Thus, on a complete bipartite graph, one broadcast per vertex can replace $O(n)$ separate point-to-point transmissions in each iteration.  

\section{Boolean Representation of the Messages} \label{sec:6}
We now introduce the framework used in the proofs of our main results. The key idea is to threshold the messages at the optimal bottleneck value $W^*$ and study the resulting Boolean dynamics. We first motivate this thresholding and then establish structural properties that will be used in the subsequent analysis.

As a thought experiment, assume that, after sufficiently many iterations, the messages equal the minimum bottleneck values among perfect matchings that include or exclude the corresponding edge. If $(u,v) \in M^*$, then including the edge is compatible with the optimal matching whose bottleneck value is $W^*$. Excluding the edge, however, rules out $M^*$. Since $M^*$ is the unique MMWM, every perfect matching that excludes $(u,v)$ has bottleneck cost greater than $W^*$. Thus, in the idealized setting, $m_{u \rightarrow v} = W^*$ and $\bar{m}_{u \rightarrow v} > W^*$. On the other hand, if $(u,v) \notin M^*$, then excluding the edge leaves $M^*$ feasible, whereas including it rules out the unique optimal matching. Hence, $m_{u \rightarrow v} > W^*$ and $\bar{m}_{u \rightarrow v} = W^*$. To summarize, under the idealized interpretation: 

\begin{itemize}
    \item If $(u,v) \in M^*$:  $m_{u \rightarrow v} \leq W^*$,  $\bar{m}_{u \rightarrow v} > W^*$.
    \item If $(u,v) \notin M^*$:  $m_{u \rightarrow v} > W^*$,  $\bar{m}_{u \rightarrow v} \leq W^*$. 
\end{itemize}

This dichotomy shows that the messages along edges of the optimal matching exhibit a distinct behavior relative to $W^*$. The exact numerical values of the messages are not needed to identify $M^*$; it suffices to know their position relative to $W^*$. We therefore replace the real-valued messages with Boolean messages obtained by thresholding at $W^*$. More precisely, define the thresholded  messages as
\begin{align}
    x_{u \rightarrow v}^{(k)} &= \mathds{1} \{ m_{u \rightarrow v}^{(k)} \leq W^*\}, \label{eq:bm}\\
    y_{u \rightarrow v}^{(k)} &= \mathds{1} \{ \bar{m}_{u \rightarrow v}^{(k)} \leq W^*\}. \label{eq:bm'}
\end{align}
Thresholding the messages at the fixed level $W^*$ allows us to view the evolution of messages on the graph $G$ as a Boolean system. 

\begin{table}[h]
    \centering
    \begin{tabular}{c|c|c}
        edge & $x$-messages & $y$-messages \\
        \hline
        $e \in M^*$     & $1$ & $0$ \\
        $e \notin M^*$  & $0$ & $1$ \\
    \end{tabular}
    \caption{Target behavior of the thresholded messages after sufficiently many iterations.}
    \label{tab:2}
\end{table}

In terms of thresholded messages, the distinction described above leads to the target behavior summarized in Table~\ref{tab:2}.
We highlight that this thresholding is used solely for the analysis and it does not modify the algorithm or require the nodes to know $W^*$. One of its benefits is that the original max and min message updates reduce to simple conjunctions and disjunctions.

 \begin{lemma}\label{lem:1}
        The thresholded messages satisfy
        \begin{align}
            x_{u \rightarrow v}^{(0)} &= \alpha_{uv}, \quad y_{u \rightarrow v}^{(0)} = 1, \label{eq:binit}\\ 
            x_{u \rightarrow v}^{(k+1)} &= \alpha_{uv} \wedge \left( \bigwedge_{l \in N(u) \setminus \{v\}} y_{l \rightarrow u}^{(k)} \right), \label{eq:bmu}\\
            y_{u \rightarrow v}^{(k+1)} &= \bigvee_{l \in N(u) \setminus \{v\}} x_{l \rightarrow u}^{(k)},\label{eq:bm'u}
        \end{align}
        where $\alpha_{uv} = \mathds{1} \{ w_{uv} \leq W^*\}$. 
\end{lemma}

\begin{Proof}
    The initialization equations follow directly from the definitions. Since $W^*$ is fixed, the statement $\max \{b_1,b_2, \cdots, b_n\} \leq W^*$ is equivalent to $b_1\leq W^*, \:b_2\leq W^*, \cdots, \: b_n \leq W^*$, while the statement $\min \{b_1,b_2, \cdots, b_n \} \leq W^*$ is equivalent to the existence of some $i \in [n]$ with $b_i\leq W^*$. Applying this to the update rules of \eqref{eq:m} and \eqref{eq:m'}, respectively, we obtain \eqref{eq:bmu} and \eqref{eq:bm'u}.
\end{Proof}

The update rules of \eqref{eq:bmu} and \eqref{eq:bm'u} express each thresholded message as a function of the incoming messages at its sending vertex. We can therefore collect all thresholded messages into a single vector and describe their simultaneous (synchronous) update by a map $F$. Specifically, let
\begin{align}
    \mathbf{x}^{(k)} &= \left(x_{u \rightarrow v}^{(k)}: u \rightarrow v \in \vec{E}\right), \\
    \mathbf{y}^{(k)} &= \left(y_{u \rightarrow v}^{(k)}: u \rightarrow v \in \vec{E}\right), \\
    \mathbf{z}^{(k)} &= \left(\mathbf{x}^{(k)}, \mathbf{y}^{(k)}\right).
\end{align} 
We index the elements of $\mathbf{z}$ by $\mathcal{I} = \vec{E} \times \{0,1\}$, with 
\begin{align}
    z_{(u \rightarrow v,\:1)} = x_{u \rightarrow v}, \quad z_{(u \rightarrow v,\: 0)} = y_{u \rightarrow v}.
\end{align}
Here, $1$ and $0$ distinguish the two types of messages.

For any Boolean vector $\mathbf{z} = (\mathbf{x}, \: \mathbf{y})$, define the update map $F:\{0,1\}^{2|\vec{E}|} \rightarrow \{0,1\}^{2|\vec{E}|}$ by $F(\mathbf{z}) = (F_i(\mathbf{z}): i \in \mathcal{I})$, where 
\begin{align}
    F_{(u \rightarrow v, \:1)}\left(\mathbf{z}\right) &= \alpha_{uv} \wedge \left( \bigwedge_{l \in N(u) \setminus \{v\}} y_{l \rightarrow u} \right) =  \alpha_{uv} \wedge \left( \bigwedge_{l \in N(u) \setminus \{v\}} z_{(l \rightarrow u,\:0)} \right), \label{eq:19}\\
    F_{(u \rightarrow v, \:0)}\left(\mathbf{z}\right) &= \bigvee_{l \in N(u) \setminus \{v\}} x_{l \rightarrow u} = \bigvee_{l \in N(u) \setminus \{v\}} z_{(l \rightarrow u,\:1)}. \label{eq:20}
\end{align}
Thus, the synchronous evolution of thresholded messages is given by
\begin{align}
    \mathbf{z}^{(k+1)} = F(\mathbf{z}^{(k)}).
\end{align}

A key property used in our proofs is the monotonicity of the update map $F$, which we establish next.

\begin{lemma} \label{lem:mono}
    The update map $F$ is coordinatewise nondecreasing. Furthermore, 
    \begin{align}
        F(\mathbf{z}^{(0)}) \leq \mathbf{z}^{(0)} \label{eq:21}
    \end{align} elementwise. 
\end{lemma}

\begin{Proof}
    Recall that both conjunctions and disjunctions are nondecreasing (i.e., given  binary vectors $\mathbf{a} \leq \mathbf{b}$ elementwise, $\wedge_i a_i \leq \wedge_i b_i$ and $\vee_i a_i \leq \vee_i b_i$). From \eqref{eq:19} and \eqref{eq:20}, we see that each coordinate of $F$ consists of conjunctions, disjunctions and constants, hence, $F$ is coordinatewise nondecreasing. For the second part, from the update rules of \eqref{eq:bmu} and \eqref{eq:bm'u}, we have
    \begin{align}
             x_{u \rightarrow v}^{(1)} &= \alpha_{uv} \wedge \left( \bigwedge_{l \in N(u) \setminus \{v\}} y_{l \rightarrow u}^{(0)} \right) \leq \alpha_{uv} = x_{u \rightarrow v}^{(0)}, \\
            y_{u \rightarrow v}^{(1)} &= \bigvee_{l \in N(u) \setminus \{v\}} x_{l \rightarrow u}^{(0)} \leq 1 =  y_{u \rightarrow v}^{(0)},
        \end{align}
    equivalently, $F(\mathbf{z}^{(0)}) \leq \mathbf{z}^{(0)}$.
\end{Proof}

Repeatedly applying the update map $F$ to the inequality in  \eqref{eq:21} and using its monotonicity, we obtain that the thresholded message sequences are nonincreasing.

\begin{corollary} \label{cor:1_}
    For any directed edge $u \rightarrow v$, the sequences $\big\{ x_{u \rightarrow v}^{(k)}\big\}$ and $\big\{y_{u \rightarrow v}^{(k)}\big\}$ are nonincreasing in $k$.
\end{corollary}

\section{Correctness Under Synchronous Updates} \label{sec:7}
We use the Boolean representation developed in the previous section to prove the correctness of the proposed algorithm under synchronous message updates. We show that the thresholded messages attain the target values in Table~\ref{tab:2} by iteration $2n$. However, correct edge decisions do not require all messages to have attained these values. As we show below, for every $k \geq n$, the decision quantities satisfy 
\begin{align}
    D_e^{(k)} <0 \quad \text{if } e \in M^*, \qquad D_e^{(k)} > 0 \quad  \text{if } e \notin M^*.
\end{align}
Thus, the algorithm selects exactly the edges of $M^*$ after at most $n$ iterations.

Rather than analyzing each edge individually, we classify edges both by their role in $M^*$ and by their weight. For a vertex $u \in T \cup S$, let $p(u)$ denote the vertex to which $u$ is matched in $M^*$. We refer to edges $(u,p(u))$ as \emph{matched} edges and to edges $(u,v)$, with $v \neq p(u)$, as \emph{unmatched} edges. Furthermore, edges whose weights do not exceed the threshold $W^*$ are called \emph{light} edges, whereas those whose weights exceed $W^*$ are called \emph{heavy} edges. Since every matched edge belongs to $M^*$, its weight is at most $W^*$. Thus, every matched edge is light, or equivalently, every heavy edge is unmatched. Consequently, each edge belongs to one of the three disjoint categories: \emph{matched} edges, \emph{heavy} edges, and \emph{unmatched light} edges.

\textbf{Step 1: Invariant messages.}
We start by identifying the thresholded messages that remain unchanged throughout the execution of the algorithm.  
    
\begin{lemma} \label{lem:2}
For every iteration $k \geq 0$, and for any directed heavy edge $u \rightarrow v$, 
    \begin{align}
        x_{u \rightarrow v}^{(k)} = 0.
    \end{align}
\end{lemma}

\begin{Proof}
    Since the edge is heavy, $\alpha_{uv} =0$. The claim follows by substituting $\alpha_{uv} =0$ in \eqref{eq:binit} and \eqref{eq:bmu}.
\end{Proof}

\begin{lemma} \label{lem:3}
    For every iteration $k \geq 0$, the following hold.
    \begin{itemize}
        \item[(i)] For every matched directed edge $u \rightarrow p(u)$, 
        \begin{align}
            x_{u \rightarrow p(u)}^{(k)} = 1. \label{eq:inv1}
        \end{align}
        \item[(ii)] For every unmatched directed edge $u \rightarrow v$, with $v ~\neq~ p(u)$,
        \begin{align}
            y_{u \rightarrow v}^{(k)} = 1.
        \end{align}
    \end{itemize}
\end{lemma}

\begin{Proof}
    We induct on $k$. When $k = 0$, $x_{u \rightarrow p(u)} ^{(0)} = \alpha_{up(u)} =1$, where the last equality follows since $(u,p(u)) \in M^*$, hence $w_{up(u)} \leq W^*$. Moreover, $y_{u \rightarrow v}^{(0)} =1$ by definition, hence both (i) and (ii) hold in the base case. Assume inductively that (i) and (ii) hold at iteration $k$. First, we show that (i) holds in iteration $k+1$. Every incoming edge $l \rightarrow u$, with $l \neq p(u)$, is unmatched, and thus, by the induction hypothesis of (ii), $y_{l \rightarrow u}^{(k)} = 1$. Substituting in the update rule of \eqref{eq:bmu}, we get
    \begin{align}
        x_{u \rightarrow p(u)}^{(k+1)} = 1 \wedge \left( \bigwedge_{l \in N(u) \setminus \{p(u)\}} 1\right) =1.
    \end{align}
    Next, we show that (ii) holds at iteration $k+1$. From the update rule of  \eqref{eq:bm'u}, we have
    \begin{align}
        y_{u \rightarrow v}^{(k+1)} = \bigvee_{l \in N(u)\setminus \{v\}}x_{l \rightarrow u}^{(k)} = x_{p(u) \rightarrow u}^{(k)} \vee \left( \bigvee_{l \in N(u) \setminus \{v,p(u)\}} x_{l \rightarrow u}^{(k)}\right) \nonumber  
        = 1, 
    \end{align}
    where the last equality follows from the induction hypothesis of (i), $x_{p(u) \rightarrow u}^{(k)} = 1$.
\end{Proof}

Since every heavy edge is unmatched, Lemma~\ref{lem:2} and the second part of Lemma~\ref{lem:3} fully characterize the evolution of thresholded messages corresponding to heavy edges. In particular, for any directed \emph{heavy} edge $u \rightarrow v$, and every $k \geq 0$, 
\begin{align}
    x_{u \rightarrow v}^{(k)} = 0, \qquad y_{u \rightarrow v}^{(k)} =1.
\end{align}
It remains to analyze the messages on light edges, namely, the $y$-messages on matched edges and the $x$-messages on light unmatched edges.

\textbf{Step 2: Removing heavy edges.}
Next, we show that thresholded messages corresponding to heavy edges do not affect the dynamics of thresholded messages on light edges. As a result, to analyze the light edges it suffices to consider the messages only on the subgraph $G_\tau = (T,S,E_\tau)$, which is obtained from the original graph $G$ by deleting all edges whose weights exceed the threshold $W^*$, that is, $E_\tau = \{e \in E: w(e) \leq W^* \}$. We refer to $G_\tau$ as the light-edge graph since it consists of all light edges of $G$.

\begin{lemma}\label{lem:4}
    For every directed light edge $u \rightarrow v$, the thresholded updates reduce to 
    \begin{align}
        x_{u \rightarrow v}^{(k+1)} &= \bigwedge_{l \in N_\tau(u) \setminus \{ v\}} y_{l \rightarrow u }^{(k)}, \label{eq:27} \\
        y_{u \rightarrow v}^{(k+1)} & = \bigvee_{l \in N_\tau(u) \setminus \{v\}} x^{(k)}_{l \rightarrow u}, \label{eq:28}
    \end{align}
    where $N_\tau(u) = \{ l \in N(u): w_{lu} \leq W^* \}$ denotes the neighborhood of $u$ in  $G_\tau$.
\end{lemma}

\begin{Proof}
    Fix any directed light edge $u \rightarrow v$. Since the edge is light, $\alpha_{uv} =1$ and we can rewrite the update rule of  \eqref{eq:bmu} as
    \begin{align}
        x_{u \rightarrow v}^{(k+1)} &= \bigwedge_{l \in N(u) \setminus \{ v\}} y_{l \rightarrow u }^{(k)} \\
        &= \left( \bigwedge_{l \in N_\tau(u) \setminus \{ v\}} y_{l \rightarrow u }^{(k)} \right) \wedge  \left( \bigwedge_{l \in N(u)  \setminus N_\tau(u)} y_{l \rightarrow u }^{(k)} \right). \label{eq:30}
    \end{align}
     Because every heavy edge is unmatched, by the second part of Lemma~\ref{lem:3}, $y_{l \rightarrow u}^{(k)} = 1$ for all $l \in N(u)  \setminus N_\tau(u)$. Hence, the second conjunction in  \eqref{eq:30} is $1$ and we obtain  \eqref{eq:27}. Similarly, we can rewrite the update rule of  \eqref{eq:bm'u} as
     \begin{align}
         y_{u \rightarrow v}^{(k+1)} &= \bigvee_{l \in N(u) \setminus \{ v\}} x_{l \rightarrow u }^{(k)} \\
         &= \left( \bigvee_{l \in N_\tau(u) \setminus \{ v\}} x_{l \rightarrow u }^{(k)} \right) \vee \left( \bigvee_{l \in N(u) \setminus N_\tau(u)} x_{l \rightarrow u }^{(k)}\right). \label{eq:32}
     \end{align}
    By Lemma~\ref{lem:2}, the second disjunction in  \eqref{eq:32} is $0$, and we obtain  \eqref{eq:28}.
\end{Proof}

\begin{figure}[t]
    \centering
    \begin{subfigure}[t]{0.31\linewidth}
        \centering
        \includegraphics[width=0.7\linewidth]{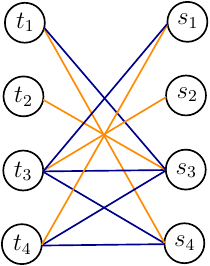}
        \caption{}
    \end{subfigure}\hfill
    \begin{subfigure}[t]{0.31\linewidth}
        \centering
        \includegraphics[width=0.7\linewidth]{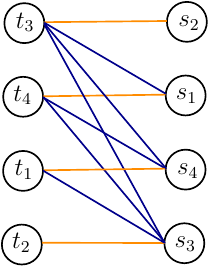}
        \caption{}
    \end{subfigure}\hfill
    \begin{subfigure}[t]{0.31\linewidth}
        \centering
        \includegraphics[width=0.7\linewidth]{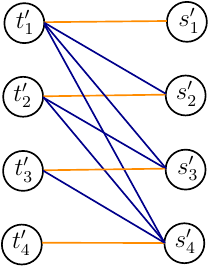}
        \caption{}
    \end{subfigure}
    \caption{An illustrative example of the reordering of Lemma~\ref{lem:5}. In (a) we have the light-edge graph $G_\tau$. Edges in orange correspond to edges of the unique perfect matching ($M^* = \{(t_1,s_4), \ (t_2,s_3), \ (t_3,s_2), \ (t_4,s_1) \}$). In (b) we reorder the vertices according to Lemma~\ref{lem:5} and in (c) we relabel them. Edges $(t_i',s_i')$ are in the perfect matching and a vertex $t_i'$ might have $s_j'$ as a neighbor only if $j \geq i$.}
    \label{fig:reordering}
\end{figure}

\textbf{Step 3: Message propagation on the light-edge graph.} 
We now exploit the fact that the light-edge graph $G_\tau$ has a unique perfect matching, namely $M^*$. This allows us to use a result of \cite{golumbic2001uniquely} to reorder the vertices of $G_\tau$ in a form that makes the remaining message dynamics easier to analyze. An illustrative example of Lemma~\ref{lem:5} is shown in Fig.~\ref{fig:reordering}.

\begin{lemma}\label{lem:5}
    Consider the light-edge graph $G_\tau = (T,S,E_\tau)$. We can reorder the vertices of $T$, $t_1', t_2', \ldots, t_n'$ and the vertices of $S$, $s_1',s_2',\ldots,s_n'$ such that $(t_i',s_i')\in M^*$, $1\leq i \leq n$, and $(t_i',s_j') \notin E_\tau$ for $1\leq j < i \leq n$. 
\end{lemma}

\begin{Proof}
   First, note that $M^*$ is the unique perfect matching of $G_\tau$. If $G_\tau$ had a second perfect matching, then its bottleneck value would not exceed the optimal $W^*$, since no edge in $G_\tau$ has higher weight. However, this second matching contradicts the uniqueness of $M^*$. Now, the lemma follows as a special case of \cite[Theorem~3.1]{golumbic2001uniquely}. To keep the presentation self-contained, we provide a proof of this special case below.

   An important property of $G_\tau$, stemming from the uniqueness of the perfect matching, is that it contains a vertex of degree one in $S$. Assume for contradiction that every vertex of $S$ has degree at least two. Start from any $\bar{s}_1 \in S$. Let $\bar{t}_1$ be the vertex matched to $\bar{s}_1$ in $M^*$. Since $\bar{s}_1$ has at least two neighbors, we can choose a neighbor $\bar{t}_2 \neq \bar{t}_1$ such that $(\bar{t}_2, \bar{s}_1) \in E_\tau$. Let $\bar{s}_2$ be the vertex matched to $\bar{t}_2$ in $M^*$. Repeating this construction we obtain an alternating walk $\{(\bar{s}_1, \bar{t}_2), \: (\bar{t}_2, \bar{s}_2), \: (\bar{s}_2, \bar{t}_3), (\bar{t}_3, \bar{s}_3), \ldots \:\}$, where each edge $(\bar{s}_i, \bar{t}_{i+1})$ is not included in $M^*$, while each edge $(\bar{t}_{i+1}, \bar{s}_{i+1})$ is included in $M^*$. Let $\bar{s}$ be the first vertex of $S$ being repeated in the walk. Then, the segment between the consecutive occurrences of $\bar{s}$ forms an alternating cycle with respect to $M^*$. Replacing the matched edges of this cycle with its unmatched edges produces a second perfect matching of $G_\tau$, contradicting the uniqueness of $M^*$. Therefore, $S$ contains a vertex of degree one in $G_\tau$.

   We now prove the reordering claim by induction on the size $n$ of the bipartitions. When $n=1$ we have only one edge and the result is immediate. Assume inductively that the statement holds for every bipartite graph with $n-1$ vertices in each bipartition and a unique perfect matching. Choose a vertex of degree one $s_1' \in S$, and let $t_1' \in T$ be such that $(t_1',s_1') \in M^*$. By removing the vertices $t_1'$ and $s_1'$, the remaining graph has the unique perfect matching $M^* \setminus \{(t_1', s_1')\}$, otherwise a different perfect matching of the remaining graph together with $(t_1',s_1')$ would yield a second perfect matching of $G_\tau$. By the induction hypothesis, the remaining vertices can be ordered as $t_2', \ldots, t_n'$ and $s_2', \ldots, s_n'$ such that $(t_i',s_i') \in M^*$, and  $(t_i',s_j') \notin E_\tau$ for $2 \leq j <i \leq n$. Since $s_1'$ has only one neighbor, $t_1'$, we get $(t_i',s_1') \notin E_\tau$ for $i \geq 2$. Therefore, $(t_i',s_i') \in M^*$ and $(t_i',s_j') \notin E_\tau$ for $1 \leq j < i \leq n$, as desired. 
\end{Proof}

\begin{figure}[t]
    \centering
    \begin{subfigure}[t]{0.31\linewidth}
        \centering
        \includegraphics[width=0.84\linewidth]{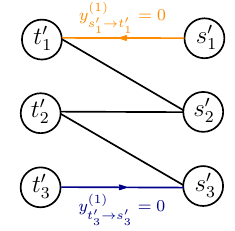}
        \caption{}
    \end{subfigure}\hfill
    \begin{subfigure}[t]{0.31\linewidth}
        \centering
        \includegraphics[width=0.84\linewidth]{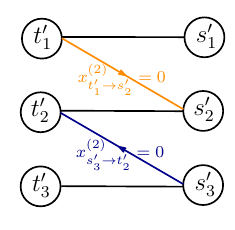}
        \caption{}
    \end{subfigure}\hfill
    \begin{subfigure}[t]{0.31\linewidth}
        \centering
        \includegraphics[width=0.84\linewidth]{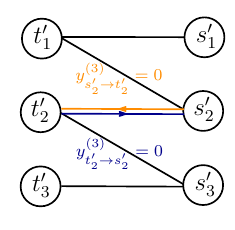}
        \caption{}
    \end{subfigure}
    \caption{An illustrative example of the two-sided propagation of zero thresholded messages on the reordered light-edge graph. In (a), zero $y$-messages start propagating from the top and the bottom along matched edges. In (b), these force zero $x$-messages on adjacent light unmatched edges. In (c), the zero $x$-messages in turn force zero $y$-messages on the next matched edge.
    The propagation from the top (orange) corresponds to Lemma~\ref{lem:6} and Corollary~\ref{cor:1}, while the propagation from the bottom (blue) corresponds to Lemma~\ref{lem:7} and Corollary~\ref{cor:2}.}
    \label{fig:prp}
\end{figure}

Under this reordering, we analyze the $y$-messages on matched edges $(t_i',s_i')$ and the $x$-messages on light unmatched edges $(t_i',s_j') \in E_\tau$, where $j > i$. The key observation behind the next lemma is that, starting from the top, zero $y$-messages propagate successively from right to left along matched edges, advancing by one matched edge every two iterations. Moreover, by monotonicity, once a $y$-message becomes zero it remains zero in all subsequent iterations. An illustrative example of the message propagation characterized by the following lemmas and corollaries is shown in Fig.~\ref{fig:prp}.

\begin{lemma}\label{lem:6}
    For every $k \in [n],$ $y_{s_k'\rightarrow t_k'}^{(2k-1)} = 0.$
\end{lemma}

\begin{Proof}
    We induct on $k$. When $k=1$, from Lemma~\ref{lem:5} we know that $s_1'$ has only one neighbor in $G_\tau$, $t_1'$. Hence, the disjunction in  \eqref{eq:28} is empty, so $y_{s_1' \rightarrow t_1'}^{(1)} = 0$. Assume inductively $y_{s_r' \rightarrow t_r'}^{(2r-1)} = 0$, for every $r<k$. Adapting the update rule of  \eqref{eq:28} under the reordering of Lemma~\ref{lem:5}, we have
    \begin{align}
        y_{s_k' \rightarrow t_k'}^{(2k-1)} = \bigvee_{i<k: \:(t_i',s_k') \in E_\tau} x_{t_i' \rightarrow s_k'}^{(2k-2)}. \label{eq:33}
    \end{align}
    For any $(t_i',s_k') \in E_\tau$ with $i < k$, from the update rule of  \eqref{eq:27} under the reordering of vertices, we have
    \begin{align}
        x_{t_i' \rightarrow s_k'}^{(2k-2)} = \bigwedge_{j \geq i: \:j\neq k, \: (s_j',t_i') \in E_\tau} y_{s_j' \rightarrow t_i'}^{(2k-3)}. \label{eq:34}
    \end{align}
    The conjunction of  \eqref{eq:34} includes the term $y_{s_i' \rightarrow t_i'}^{(2k-3)}$. By the induction hypothesis, $y_{s_i' \rightarrow t_i'}^{(2i-1)} =0$. By Corollary~\ref{cor:1_}, the updates are nonincreasing, and since $2i-1 \leq 2k-3$, we get that $y_{s_i' \rightarrow t_i'}^{(2k-3)} =0$. Substituting in  \eqref{eq:34} yields $ x_{t_i' \rightarrow s_k'}^{(2k-2)} = 0$. Substituting in  \eqref{eq:33} concludes the proof.  
\end{Proof}

Lemma~\ref{lem:6} also determines the behavior of $x$-messages from left to right on light unmatched edges. Once $y_{s_i' \rightarrow t_i'}$ becomes zero, every $x$-message sent from $t_i'$ along a light unmatched edge $(t_i',s_j') \in E_\tau$, with $j >i$, becomes zero in the next iteration. By monotonicity, these $x$-messages remain zero in all subsequent iterations.

\begin{corollary} \label{cor:1}
    For any edge $(t_i',s_j') \in E_\tau$ with $j>i$, and for every $k \geq 2i$, $x_{t_i' \rightarrow s_j'}^{(k)} = 0$. 
\end{corollary}

\begin{Proof}
    By Lemma~\ref{lem:6}, $y_{s_i' \rightarrow t_i'}^{(2i-1)} =0$. Substituting in the update rule of  \eqref{eq:27}, we get $x_{t_i' \rightarrow s_j'}^{(2i)} = 0$. Since the updates are nonincreasing, $x_{t_i' \rightarrow s_j'}^{(k)} = 0$ for every $k \geq 2i$.
\end{Proof}

The next lemma is based on a similar observation as Lemma~\ref{lem:6}. Starting from the bottom, zero $y$-messages propagate from left to right along the matched edges, advancing by one matched edge every two iterations.
\begin{lemma} \label{lem:7}
    For every $k \in [n]$, $y_{t'_k \rightarrow s'_k}^{(2(n-k)+1)}  =0.$
\end{lemma}

\begin{Proof}
    The proof follows a similar line of reasoning as the proof of Lemma~\ref{lem:6}. We induct descending on $k$. When $k=n$, the only neighbor of $t_n'$ in $G_\tau$ is $s_n'$, thus the disjunction in the update rule of  \eqref{eq:28} is empty and $y_{t_n' \rightarrow s_n'}^{(1)} =0$. Assume inductively $y_{t_r' \rightarrow s_r'}^{(2(n-r)+1)}= 0$ for every $r >k$. We have 
    \begin{align}
        y_{t_k' \rightarrow s_k'}^{(2(n-k)+1)} = \bigvee_{j > k: (s_j', t_k') \in E_\tau} x_{s_j' \rightarrow t_k'}^{(2(n-k))}. \label{eq:35}
    \end{align}
    For any $(s_j',t_k') \in E_\tau$ with $j > k$, 
    \begin{align}
        x_{s_j' \rightarrow t_k'}^{(2(n-k))} = \bigwedge_{i \leq j:\: i \neq k, \:(t_i',s_j') \in E_\tau} y_{t_i' \rightarrow s_j'}^{(2(n-k)-1)}. \label{eq:36}
    \end{align}
    The conjunction of  \eqref{eq:36} includes the term $y_{t_j' \rightarrow s_j'}^{(2(n-k)-1)}$. By the induction hypothesis, $y_{t_j' \rightarrow s_j'}^{(2(n-j)+1)} =0$. Since the updates are nonincreasing and $2(n-j)+1 \leq 2(n-k)-1$, we get that $y_{t_j' \rightarrow s_j'}^{(2(n-k)-1)} =0$. Substituting in  \eqref{eq:36} yields $x_{s_j' \rightarrow t_k'}^{(2(n-k))} = 0$. Substituting in  \eqref{eq:35} concludes the proof.
\end{Proof}

As in Lemma~\ref{lem:6}, the propagation of zero $y$-messages determines the behavior of the corresponding $x$-messages on light unmatched edges. Once $y_{t_j' \rightarrow s_j'}$ becomes zero, every $x$-message sent from $s_j'$ along a light unmatched edge $(s_j',t_i') \in E_\tau,$ with $j>i$, becomes zero in the next iteration and remains zero in all subsequent iterations.

\begin{corollary} \label{cor:2}
    For any edge $(s_j', t_i') \in E_\tau$ with $j>i$, and for every $k \geq 2(n-j+1)$, $x_{s_j' \rightarrow t_i'}^{(k)} = 0$.
\end{corollary}

\begin{Proof}
    By Lemma~\ref{lem:7}, $y_{t_j' \rightarrow s_j'}^{(2(n-j)+1)} = 0$. Substituting in the update rule of  \eqref{eq:27}, we get $x_{s_j' \rightarrow t_i'}^{(2(n-j+1))} = 0$. Since the updates are nonincreasing, $x_{s_j' \rightarrow t_i'}^{(k)} = 0$ for every $k \geq 2(n-j+1)$.
\end{Proof}

Combining Lemmas~\ref{lem:6} and~\ref{lem:7} with Corollaries~\ref{cor:1} and~\ref{cor:2}, and recalling the invariant message values established in Step~1 of the proof, shows that by iteration $2n$ all thresholded messages have reached the target values in Table~\ref{tab:2} and remain there in subsequent iterations.

\begin{corollary}\label{cor:stab_2n}
    For every iteration $k \geq 2n$, and for any directed edge $u \rightarrow v$,
    \begin{align}
        (x_{u \rightarrow v}^{(k)},\: y_{u \rightarrow v}^{(k)})= \begin{cases}
            (1,\: 0), & v= p(u), \\
            (0,\:1), & v \neq p(u).
        \end{cases}
    \end{align}
\end{corollary}

Lemmas~\ref{lem:6} and~\ref{lem:7} characterize the propagation of zero $y$-messages along the matched edges from opposite ends of the ordering. These two propagation processes advance toward one another and overlap by iteration $n$. Therefore, for every matched edge, at least one of its two directed $y$-messages is zero by iteration $n$.  

\begin{corollary}\label{cor:3}
    For every $i \in [n]$ and $k \geq n$, either $y_{s_i' \rightarrow t_i'}^{(k)} = 0$ or $y_{t_i' \rightarrow s_i'}^{(k)} = 0$.
\end{corollary}

\begin{Proof}
    For any $1 \leq i \leq \lceil n/2 \rceil$, we have $2i-1 \leq n$. Hence, by Lemma~\ref{lem:6} and monotonicity, $y_{s_i' \rightarrow t_i'}^{(k)} = 0$ for every $k \geq n$. For any $\lceil n/2 \rceil +1 \leq i \leq n$, we have $2(n-i) + 1 \leq n$. Hence, by Lemma~\ref{lem:7} and monotonicity, $y_{t_i' \rightarrow s_i'}^{(k)} = 0$ for every $k \geq n$.
\end{Proof}

An analogous two-sided propagation holds for the $x$-messages on light unmatched edges.

\begin{corollary}\label{cor:4}
    For any edge $(t_i',s_j') \in E_\tau$ with $j>i$, and for every $k \geq n$, either $x_{t_i' \rightarrow s_j'}^{(k)} =0$ or $x_{s_j' \rightarrow t_i'}^{(k)} =0$.
\end{corollary}

\begin{Proof}
    If $1 \leq i \leq \lfloor n/2\rfloor$, then $2i \leq n$, hence Corollary~\ref{cor:1} and monotonicity give $x_{t_i' \rightarrow s_j'}^{(k)} = 0$ for every $k \geq n$. Otherwise, $  i \geq \lfloor n/2\rfloor +1$. Since $j >i$, we have $j \geq \lfloor n/2\rfloor +2$, and hence $2(n-j+1) \leq n$. Corollary~\ref{cor:2} and monotonicity therefore give $x_{s_j' \rightarrow t_i'}^{(k)} = 0$ for every $k \geq n$.
\end{Proof}

\quad

\textbf{Step 4: Edge decisions.} We conclude by translating the Boolean message values established above into edge decisions. Recall that 
\begin{align*}
 x^{(k)}_{u \rightarrow v} =1 \iff  m_{u \rightarrow v}^{(k)} \leq W^*, \quad y^{(k)}_{u \rightarrow v} =1 \iff \bar{m}_{u \rightarrow v}^{(k)} \leq W^*,
\end{align*}
and for $e = (u,v)$,
\begin{align*}
    I_e^{(k)} = \max \{ m_{u \rightarrow v}^{(k)}, m_{v \rightarrow u}^{(k)}\}, \quad E_e^{(k)} = \max \{ \bar{m}_{u \rightarrow v}^{(k)}, \bar{m}_{v \rightarrow u}^{(k)}\}. 
\end{align*} 
As shown below, the edge decisions are correct by iteration $n$, even though not all thresholded messages need have stabilized by then. 
The resulting values of $I_e^{(k)}$ and $E_e^{(k)}$ relative to $W^*$, for $k\geq n$, together with the corresponding sign of $D_e^{(k)}$, are summarized in Table~\ref{tab:1} for the three edge types.

\begin{table}[h]
    \centering
    \begin{tabular}{c|c|c|c}
        type of $e$ & $I_e^{(k)}$ & $E_e^{(k)}$ & $D_e^{(k)}$ \\
        \hline
        $e \in M^*$ &  $I_e^{(k)} \leq W^*$ & $E_e^{(k)} > W^*$ & $D_e^{(k)} <0$ \\
        $e \notin M^*,$ $e$ light & $I_e^{(k)} > W^*$ & $E_e^{(k)} \leq W^*$ & $D_e^{(k)} > 0$\\
        $e \notin M^*,$ $e$ heavy & $I_e^{(k)} > W^*$ & $E_e^{(k)} \leq W^*$ & $D_e^{(k)} > 0$
    \end{tabular}
    \caption{Inclusion and exclusion costs relative to $W^*$, and their resulting decision, for each edge type when $k \geq n$.}
    \label{tab:1}
\end{table}

If $e= (u,p(u)) \in M^*$, then by the first part of Lemma~\ref{lem:3}, both directed $x$-messages on $e$ are 1, hence $I_e^{(k)} \leq W^*$. By Corollary~\ref{cor:3}, for $k \geq n$, at least one directed $y$-message is 0, and hence $E_e^{(k)} > W^*$. Therefore, $D_e^{(k)} <0$ for every $k \geq n$. If $e \notin M^*$ is light, by the second part of Lemma~\ref{lem:3} both directed $y$-messages are 1, hence $E_e^{(k)} \leq W^*$. By Corollary~\ref{cor:4}, for $k \geq n$, at least one $x$-message is 0, so $I_e^{(k)} > W^*$. Hence $D_e^{(k)} > 0$. Finally, if $e$ is heavy, Step~1 establishes that both directed $x$-messages are 0 and both directed $y$-messages are 1. Thus, $E_e^{(k)} \leq W^* < I_e^{(k)}$, and $D_e^{(k)} >0$ for every $k \geq 0$.

Therefore, by the end of iteration $n$ the algorithm selects exactly the edges of  $M^*$, completing the proof of Theorem~\ref{thm:1}. 

\section{Correctness Under Totally Asynchronous Scheduling}
\label{sec:8}
So far, we have assumed synchronous updates, with all messages from one iteration available before the next iteration begins. In this section, we study the correctness of the algorithm under the totally asynchronous model of Bertsekas and Tsitsiklis \cite{bertsekas2015parallel}.

Operationally, the totally asynchronous model can be viewed as follows. In the bipartite graph $G$, each node wakes up at arbitrary times and decides to update an arbitrary subset of its outgoing messages. To compute any such message, the node uses the incoming messages that are available to it at that time. Because of communication delays, some of these incoming messages may be recent while others may be substantially older. Once an outgoing message is updated, it is transmitted to the neighboring node, but its delivery may itself be delayed. Messages sent at different times may arrive out of order, thus, a newly received value may have been generated earlier than the value it replaces. 

Formally, let $\mathcal{T} = \{0,1,2,\ldots \}$ denote the set of times at which one or more directed messages are updated. Note that, the index $t \in \mathcal{T}$ serves only to order update events and does not represent a synchronous iteration. Recall the index set $\mathcal{I} = \vec{E}\times \{0,1\}$, where the index $(u \rightarrow v, 1)$ corresponds to the message $m_{u \rightarrow v}$, and $(u \rightarrow v, 0)$ corresponds to $\bar{m}_{u \rightarrow v}$. For each message $i \in \mathcal{I}$, let $\mathcal{T}_i$ denote the set of times at which message $i$ is updated. When message $i$ is updated at time $t \in \mathcal{T}_i$, the incoming messages used in its computation may have been generated at different times. For messages $i,j \in \mathcal{I}$ and $t \in \mathcal{T}_i$, let $\tau_j^i(t) \in \{0,1,\ldots,t \}$  denote the time index associated with the version of message $j$ used to update message $i$ at time $t$.\footnote{Note that, owing to the generality of the model, two outgoing messages of the same node that are updated at the same time may use different versions of a common incoming message. The case in which all messages updated by a node use the same versions of their incoming messages is included as a special case.}

For $i = (u \rightarrow v,\ 1)$, corresponding to $m_{u \rightarrow v}$, 
\begin{align}
    m_{u \rightarrow v}{(t+1)} & = \begin{cases}
    \max \left\{w_{uv},\ \ \max_{l \in N(u)\setminus \{v\}} \bar{m}_{l \rightarrow u}\left( \tau_{(l \rightarrow u,\ 0)}^{(u \rightarrow v,\ 1)}(t) \right) \right\}, & \text{if } t \in \mathcal{T}_{(u \rightarrow v,\ 1)},\\
    m_{u \rightarrow v}(t), & \text{if } t \notin \mathcal{T}_{(u \rightarrow v,\ 1)}.
\end{cases} \label{eq:m_async}
\end{align}
Similarly, for $i = (u \rightarrow v,\ 0)$, corresponding to $\bar{m}_{u \rightarrow v}$,
\begin{align}
    \bar{m}_{u \rightarrow v}(t+1) & = \begin{cases}
        \min_{l \in N(u) \setminus \{v\}} m_{l \rightarrow u} \left(\tau_{(l \rightarrow u, \ 1)}^{(u \rightarrow v,\ 0)}(t) \right), & \text{if } t \in \mathcal{T}_{(u \rightarrow v,\ 0)}, \\
        \bar{m}_{u \rightarrow v}(t), & \text{if } t \notin \mathcal{T}_{(u \rightarrow v,\ 0)},
    \end{cases} \label{eq:m'_async}
\end{align}
with the same initialization as in the synchronous case. 

We require the asynchronous schedule to satisfy the two standard total asynchronism conditions of \cite[Chapter~6, Assumption~1.1]{bertsekas2015parallel}. First, every message must be updated infinitely often, i.e., $\mathcal{T}_i$ is infinite for every $i \in \mathcal{I}$. Second, although arbitrarily old information may be used in an update, the information used cannot remain permanently stale. Formally,  for every $i, j \in \mathcal{I}$, $\lim_{t \rightarrow \infty, \ t \in \mathcal{T}_i} \tau_j^i(t) = \infty$. 

Our main result of this section is the following.
\begin{theorem}
    Let $G=(T,S,E)$ be a weighted bipartite graph, not necessarily complete, with $|T|=|S|=n$ and a unique MMWM $M^*$. Under the totally asynchronous model of operation, there exists a finite time $t'$ such that, for every $t \geq t'$, the proposed algorithm selects exactly the edges of $M^*$.
\end{theorem}

\begin{Proof}
    Define the thresholded messages under the totally asynchronous model as
    \begin{align}
        \chi_{u \rightarrow v}(t) &= \mathds{1} \{ m_{u \rightarrow v}(t) \leq W^*\},\\
        \psi_{u \rightarrow v}(t) &= \mathds{1} \{ \bar{m}_{u \rightarrow v}(t) \leq W^*\},
    \end{align}
    with $\bm{\chi}(t) = \left( \chi_{u \rightarrow v}(t): u \rightarrow v \in \vec{E}\right)$ and $\bm{\psi}(t) = \left( \psi_{u \rightarrow v}(t): u \rightarrow v \in \vec{E}\right)$.
    
    Let 
    \begin{align}
        \bm{\zeta}(t) = (\bm{\chi}(t), \bm{\psi}(t)) \in \{0,1\}^{2 |\vec{E}|}
    \end{align}
    be the Boolean vector of thresholded messages at time $t$, thus $\{ \bm{\zeta}(t)\}$ is the asynchronous Boolean trajectory of the algorithm under the totally asynchronous model. Recall that $\mathbf{z}^{(k)}$ corresponds to the Boolean vector of thresholded messages after $k$ synchronous iterations, thus $\{ \mathbf{z}^{(k)}\}$ is the synchronous trajectory of the algorithm, and $F$ is the synchronous update map of the thresholded messages.

    In the synchronous analysis, we showed that after $2n$ iterations all thresholded messages have stabilized. Equivalently, starting from $\mathbf{z}^{(0)}$ and under synchronous updates, we reach a fixed point of the update map $F$. Denote this fixed point by $\mathbf{z}^* = (\mathbf{x}^*, \mathbf{y}^*)$. As established above, when the thresholded messages attain $\mathbf{z}^*$, the algorithm correctly identifies the optimal matching. Hence,  to establish correctness under asynchronous updates, it suffices to show that the asynchronous trajectory of thresholded messages $\{\bm{\zeta}(t)\}$ stabilizes at $\mathbf{z}^*$. 
    
    To show that $\bm{\zeta}(t) \rightarrow \mathbf{z}^*$, we apply the asynchronous convergence theorem of Bertsekas and Tsitsiklis \cite[Chapter~6, Proposition~2.1]{bertsekas2015parallel}. It suffices to construct a sequence of nonempty sets $\{\Xi(k)\}$ with 
    \begin{align}
        \Xi(k+1)\subseteq \Xi(k), \quad k\geq 0,
    \end{align}
    satisfying the following two conditions.
    \begin{itemize}
    \item \emph{Synchronous convergence condition:}
    \begin{align}
        F(\bm{\xi}) \in \Xi(k+1), \quad \forall \ \bm{\xi} \in \Xi(k), \ k\geq 0,    
    \end{align}
    and every limit point of any sequence $\{ \bm{\xi}^{k}\}$ satisfying $\bm{\xi}^k \in \Xi(k)$ for all $k$ is a fixed point of $F$.

    \item \emph{Box condition:} For every $k \geq 0$, there exist sets $\Xi_i(k) \subseteq \{0,1\}$, $i \in \mathcal{I}$, such that $\Xi(k)$ is the Cartesian product
    \begin{align}
        \Xi(k) = \prod_{i \in \mathcal{I}} \Xi_i(k)
    \end{align}
    \end{itemize}

    \begin{figure}[t]
        \centering
        \includegraphics[width=0.6\linewidth]{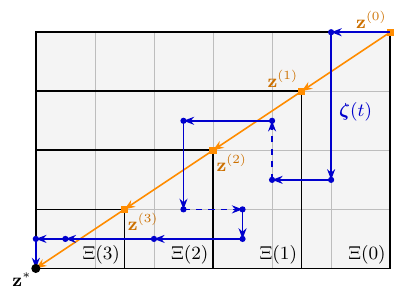}
        \caption{A schematic illustration of the nested sets $\{\Xi(k) \}$. For simplicity, we represent the state space by a two-dimensional grid. Orange squares denote the synchronous trajectory $\{\mathbf{z}^{(k)}\}$, while blue circles denote the asynchronous trajectory $\{\bm{\zeta}(t)\}$. Dashed blue arrows indicate updates based on stale information, which may temporarily move the state farther from $\mathbf{z}^*$. Each set $\Xi(k) = \{ \bm{\xi}: \mathbf{z}^* \leq \bm{\xi} \leq \mathbf{z}^{(k)}\}$ is represented by a box with lower-left corner $\mathbf{z}^*$ and upper-right corner $\mathbf{z}^{(k)}$. Since $\mathbf{z}^{(k+1)} \leq \mathbf{z}^{(k)}$, these boxes are nested. The asynchronous trajectory may enter and leave a box, since an update can still use information generated before the trajectory entered that box. Under the total asynchronism assumptions, sufficiently old information is  eventually purged out of the system. Once all updates use information from $\Xi(k)$, the trajectory can no longer leave $\Xi(k)$, and as every message is eventually updated, it enters $\Xi(k+1)$.}
        \label{fig:trj}
    \end{figure}

    We choose 
    \begin{align}
        \Xi(k) = \{ \bm{\xi} \in \{0,1\}^{2|\vec{E}|}: \mathbf{z}^* \leq \bm{\xi} \leq \mathbf{z}^{(k)}\}.
    \end{align}
    The construction is illustrated schematically in Fig.~\ref{fig:trj}, which also shows the different behavior of the synchronous and asynchronous trajectories within the nested sets $\{\Xi(k)\}$.
    
    Recall  from the synchronous analysis that
    \begin{align}
        \mathbf{z}^{(k+1)}= F(\mathbf{z}^{(k)}) \leq \mathbf{z}^{(k)}, \quad k\geq 0,
    \end{align} 
    and that $\mathbf{z}^{(k)} = \mathbf{z}^*$ for all $k \geq 2n$. Hence, $\mathbf{z}^* \leq \mathbf{z}^{(k)}$ for every $k \geq 0$, thus each $\Xi(k)$ is nonempty. Since $\mathbf{z}^{(k+1)}\leq \mathbf{z}^{(k)}$, we also have $\Xi(k+1)\subseteq \Xi(k)$, $k \geq 0$.

    We first verify the synchronous convergence condition. Let $\bm{\xi} \in \Xi(k)$. Then, 
    \begin{align}
        \mathbf{z}^* \leq \bm{\xi} \leq \mathbf{z}^{(k)}.
    \end{align}
    Since $F$ is nondecreasing and $\mathbf{z}^*$  is a fixed point of $F$,
    \begin{align}
        \mathbf{z}^* = F(\mathbf{z}^*) \leq F(\bm{\xi}) \leq F(\mathbf{z}^{(k)}) = \mathbf{z}^{(k+1)}.
    \end{align}
    Thus, $F(\bm{\xi}) \in \Xi(k+1)$. Moreover, $\mathbf{z}^{(k)} = \mathbf{z}^*$ for all $k \geq 2n$, thus $\Xi(k) = \{ \mathbf{z}^*\}$ for all $k \geq 2n$. It follows that every sequence $\{ \bm{\xi}^k\}$ satisfying $\bm{\xi}^{k} \in \Xi(k)$ for every $k \geq 0$ is eventually equal to $\mathbf{z}^*$. Since $\mathbf{z}^*$ is a fixed point of $F$, every limit point of such a sequence is a fixed point of $F$. Thus, the synchronous convergence condition is satisfied. 

    It remains to verify the box condition. For every $i \in \mathcal{I}$, define 
    \begin{align}
        \Xi_i(k) = \{ b \in \{0,1\}: z_i^* \leq b \leq z_i^{(k)}\}.
    \end{align}
    Then, $\Xi(k) = \prod_{i \in \mathcal{I}} \Xi_i(k)$, hence the box condition is satisfied. 

    Finally, $\bm{\zeta}(0) = \mathbf{z}^{(0)} \in \Xi(0)$, hence the conditions of \cite[Chapter~6, Proposition~2.1]{bertsekas2015parallel} hold. Consequently, every limit point of $\{ \bm{\zeta}(t)\}$ is a fixed point of $F$. The proof of the cited proposition establishes that, for every $k \geq 0 $, there exists a finite time $t_k$, such that $\bm{\zeta}(t) \in \Xi(k)$ for all $t \geq t_k$, i.e., $\{ \bm{\zeta}(t)\}$ eventually enters and remains in each $\Xi(k)$. Since $\Xi(k) = \{ \mathbf{z}^*\}$ for all $k \geq 2n$, it follows that $\bm{\zeta}(t) = \mathbf{z}^*$ for all $t \geq t':=t_{2n}$. By the definition of $\mathbf{z}^*$, the decision rule then selects exactly the edges of $M^*$.
\end{Proof}

\section{Discussion} \label{sec:9}
Both proofs of our main results rely on the monotonicity of the update map and the uniqueness of the MMWM. When there are multiple MMWMs, the monotonicity established in Section~\ref{sec:6} remains valid. The synchronous sequence of thresholded messages is nonincreasing and takes values in a finite set, hence it reaches a fixed point after finitely many iterations. The nested-box argument of Section~\ref{sec:8} also applies with this fixed point in place of $\mathbf{z}^*$, hence the thresholded messages reach the same fixed point under the totally asynchronous model of operation. What is no longer guaranteed is that the fixed point reached identifies an optimal matching. 

Lemma~\ref{lem:3} still holds when matched and unmatched edges are defined relative to any one chosen MMWM. That is, for any $M \in \mathcal{M^*}$, let $p_M(u)$ denote the vertex matched to $u$ in $M$. Then, for every $k \geq 0$,
\begin{align}
    x_{u \rightarrow p_M(u)}^{(k)} = 1, \quad y_{u \rightarrow v}^{(k)} =1 \quad \text{for } v \in N(u), \ v \neq p_M(u).   
\end{align}
Consider now an edge that belongs to one MMWM but not to another, say $(u',v') \in M_1$ and $(u',v') \notin M_2$, where $M_1,\: M_2 \in \mathcal{M^*}$. Applying Lemma~\ref{lem:3} with respect to $M_1$ gives 
\begin{align}
    x_{u' \rightarrow v'}^{(k)} = x_{v' \rightarrow u'}^{(k)} = 1, 
\end{align}
while applying the lemma with respect to $M_2$ gives
\begin{align}
    y_{u' \rightarrow v'}^{(k)} = y_{v' \rightarrow u'}^{(k)} = 1.
\end{align}
Thus, all four thresholded messages on $(u',v')$ remain one in every iteration. From these invariants, we can only infer that both inclusion and exclusion estimates are at most $W^*$, which does not determine the sign of $D_{(u',v')}^{(k)}$.

Moreover, the light-edge graph now has multiple perfect matchings and therefore does not admit the reordering of Lemma~\ref{lem:5}, on which the subsequent propagation argument relies. This limitation of the proof does not by itself imply that the algorithm fails. However, the following example shows that both the proposed algorithm and the BP algorithm of \cite{yuan2015belief} can fail to identify an MMWM.

\begin{exmp}
    Consider the weighted bipartite graph with 
    \begin{align}
        W = \begin{pmatrix}
            1 & 1 \\
            1 & 1
        \end{pmatrix}.
    \end{align}
    Both perfect matchings are optimal, and each edge belongs to exactly one of them. Under both the proposed algorithm and the original BP algorithm, all numerical messages equal one from the first synchronous iteration onward. Consequently, $D_e^{(k)} = 0$ for every edge and every $k \geq 1$. Thus, both algorithms stabilize but fail to identify an MMWM. 
\end{exmp}

It is important to note that the uniqueness assumption is more restrictive for the BAP than for matching problems with additive costs, e.g., maximum weight matching (MWM). In MWM, adding sufficiently small independent noise to the edge weights results in a unique optimal matching with probability one \cite{bayati2008max}. For the BAP, however, distinct matchings may share the edge that determines their cost, thus small perturbations need not break such ties.

\begin{exmp}
    Consider the weighted bipartite graph with 
    \begin{align}
        W = \begin{pmatrix}
            1 & 5 & 1 \\
            5 & 3 & 5\\
            1 & 5 & 1
        \end{pmatrix}.
    \end{align}
    The two MMWMs are $\{ (t_1,s_1),\: (t_2,s_2),\: (t_3,s_3)\}$, and $\{ (t_1,s_3),\: (t_2,s_2),\: (t_3,s_1)\}$. Both have bottleneck value $3$ attained at their common edge $(t_2,s_2)$. Adding small independent noise to each edge preserves the common bottleneck edge and these two matchings remain optimal.
\end{exmp}

Therefore, extending the proposed algorithm to recover an MMWM without the uniqueness assumption remains an open problem. 

\section{Conclusion} \label{sec:10}
In this work, we proposed an iterative message-passing algorithm for the BAP with simpler update rules than the original BP algorithm. By thresholding the messages, we reduced their analysis to a monotone Boolean system on the original graph. This reduction allowed us to prove that, on a bipartite graph with a unique optimal perfect matching, the algorithm identifies that matching within $n$ synchronous iterations and after a finite number of update events under totally asynchronous scheduling. The latter guarantee is relatively uncommon in the literature on BP for combinatorial optimization and is relevant to distributed systems in which agents update asynchronously and communicate with delays. Beyond the BAP, this work illustrates that structural properties of limiting BP messages can guide the design of simpler updates with different dynamics while retaining correctness guarantees. It also shows how a problem-specific Boolean reduction can provide an alternative to computation-tree arguments for establishing correctness. Extending the proposed algorithm and its correctness guarantees to nonbipartite graphs and to instances with multiple optimal matchings remains a direction for future work.

\section*{Acknowledgment}
The authors acknowledge the assistance of ChatGPT 5.5, ChatGPT 5.6 and Claude Fable 5.1. For the synchronous proof in Section~\ref{sec:7}, ChatGPT 5.5 suggested the reordering in Lemma~\ref{lem:5}. ChatGPT 5.6 assisted with the literature review and the editing of the manuscript. Claude Fable 5.1  generated Fig.~\ref{fig:trj} from instructions provided by the authors. The authors verified these contributions and take responsibility for any remaining errors. 

\appendices

\section{Proof of Proposition~\ref{prop:1}} \label{app:1}
The proof of Proposition~\ref{prop:1} relies on the computation-tree interpretation of the BP messages in \cite{yuan2015belief}. We first recall this construction and the corresponding interpretation of the messages. We then show that the message sequences stabilize after finitely many iterations and characterize their limiting values relative to $W^*$. Finally, we use this characterization in the limiting BP recursion to establish  \eqref{eq:limeq}.

\begin{figure}[t]
    \centering
    \begin{subfigure}[t]{0.28\linewidth}
        \centering
        \includegraphics[width=0.9\linewidth]{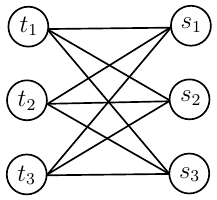}
        \caption{}
    \end{subfigure}\hfill
    \begin{subfigure}[t]{0.72\linewidth}
        \centering
        \includegraphics[width=0.9\linewidth]{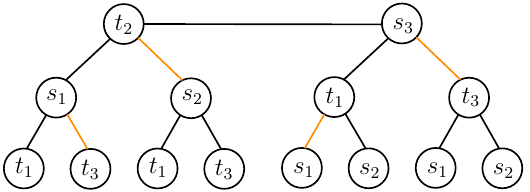}
        \caption{}
    \end{subfigure}
    \caption{A simple example of a bipartite graph and a computation tree. In (a) we have a complete bipartite graph. In (b) we have the depth-2 computation tree with root edge $(t_2,s_3)$, $T_2(t_2,s_3)$. A tree matching is highlighted in orange while edge weights are omitted for simplicity.}
    \label{fig:ct}
\end{figure}

For any edge $(u,v) \in E$, let $T_k(u,v)$ be the depth-$k$ computation tree defined as follows. When $k=0$, $T_0(u,v)$ consists solely of a copy of the edge $(u,v)$. When $k \geq 1$, we construct the computation tree recursively by reproducing the local neighborhood structure of $G$ starting from the root edge. For the copy of $u$, we create a new child vertex labeled $l$ for every $l \in N(u) \setminus \{v\}$, and connect it to $u$ by a copy of edge $(u,l)$. Similarly, from the copy of $v$, we create a new child vertex labeled $l$ for every $l \in N(v) \setminus \{u\}$, and connect it to $v$ by a copy of the corresponding edge. This creates the first level of vertices beyond the root edge. For $k>1$, the same expansion is repeated for $k-1$ additional levels, each time excluding the label of the current vertex's parent from its set of possible child labels. An illustrative example is provided in Fig.~\ref{fig:ct}. We refer to the $u$-side of $T_k(u,v)$ as the root edge $(u,v)$ together with all vertices and edges generated recursively from the copy of $u$. The $v$-side is defined analogously from the copy of $v$. 

On a computation tree $T_k(u,v)$, we define a tree matching as a set of tree edges such that every nonleaf vertex is incident to exactly one selected edge. For a tree matching, we refer to the largest edge weight among its selected edges as the bottleneck value. A minimum-bottleneck tree matching is a tree matching
with the smallest possible bottleneck value.

As shown in \cite{yuan2015belief}, the message $\mu_{u \rightarrow v}^{(k)}$ corresponds to the bottleneck value of a minimum-bottleneck tree matching on the $u$-side of $T_k(u,v)$ under the constraint that the root edge $(u,v)$ is included in the matching. On the other hand, $\bar{\mu}_{u \rightarrow v}^{(k)}$ corresponds to the bottleneck value of a minimum-bottleneck tree matching on the same $u$-side under the constraint that the root edge $(u,v)$ is excluded from the matching. Analogously, $\mu_{v \rightarrow u}^{(k)}$ and $\bar{\mu}_{v \rightarrow u}^{(k)}$ have the same interpretation on the $v$-side of $T_k(u,v)$.\footnote{Note that $I_e^{(k)}$ and $E_e^{(k)}$, as defined, correspond to the bottleneck values of minimum-bottleneck tree matchings on the full computation tree $T_k(u,v)$ when the root edge $e$ is included and excluded, respectively.}

\begin{exmp}
    Consider again the weighted bipartite graph from Example~\ref{exmp:1}, with 
    \begin{align}
        W = \begin{pmatrix} 
        4 & 5 & 5 \\
        2 & 5 & 2 \\
        4 & 3 & 1
        \end{pmatrix}.
    \end{align}
    We illustrate the computation-tree interpretation of the BP messages $\mu_{t_2 \rightarrow s_3}^{(2)}$ and $\bar{\mu}_{t_2 \rightarrow s_3}^{(2)}$. In both cases, we only need the $t_2$-side of $T_2(t_2,s_3)$, shown in Fig.~\ref{fig:ct_one_side}.
    When the root edge $(t_2,s_3)$ is included in the matching \textup{(}Fig.~\ref{fig:ct_one_side} \textup{(a)}\textup{)}, the minimum-bottleneck tree matching has bottleneck value $\max\{2,4,3 \} = 4$, and hence $\mu_{t_2 \rightarrow s_3}^{(2)} = 4$. When the root edge is excluded \textup{(}Fig.~\ref{fig:ct_one_side} \textup{(b)}\textup{)}, the minimum-bottleneck tree matching consists of $(t_2,s_1)$ and $(s_2,t_3)$, giving bottleneck value $\max\{ 2,3\} = 3$, so $\bar{\mu}_{t_2 \rightarrow s_3}^{(2)} = 3$.
    
\begin{figure}[t]
    \centering
    \begin{subfigure}[t]{0.5\linewidth}
        \centering
        \includegraphics[width=0.62\linewidth]{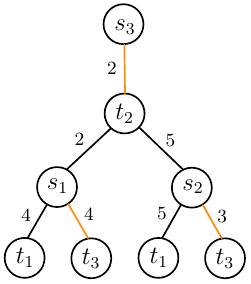}
        \caption{}
    \end{subfigure}\hfill
    \begin{subfigure}[t]{0.5\linewidth}
        \centering
        \includegraphics[width=0.62\linewidth]{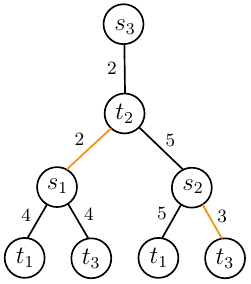}
        \caption{}
    \end{subfigure}
    \caption{Computation-tree interpretation of the BP messages on the $t_2$-side of $T_2(t_2,s_3)$. Orange edges indicate a minimum bottleneck tree matching. In (a), the root edge $(t_2,s_3)$ is constrained to be included, resulting in $\mu_{t_2 \rightarrow s_3}^{(2)} = 4$. In (b), the root edge is constrained to be excluded yielding $\bar{\mu}_{t_2 \rightarrow s_3}^{(2)} = 3$. 
     }
    \label{fig:ct_one_side}
\end{figure}

\end{exmp}

Now, we show that both message sequences converge after finitely many iterations. First, recall the update rules,
\begin{align}
    \mu_{u \rightarrow v}^{(k+1)} &= \max \{ w_{uv}, \max_{l \in N(u) \setminus \{v\}} \bar{\mu}_{l \rightarrow u}^{ (k)} \}, \label{eq:52}\\
    \bar{\mu}_{u \rightarrow v}^{ (k+1)} &= \min_{l \in N(u) \setminus \{v\}}  \max\{ \mu_{l \rightarrow u}^{(k)}, \max_{r \in N(u) \setminus \{l, v\}} \bar{\mu}_{r \rightarrow u}^{(k)} \}, \label{eq:53}
\end{align}
with $\mu_{u \rightarrow v}^{(0)} = w_{uv}$ and $\bar{\mu}_{u \rightarrow v}^{(0)} = -\infty$. Note that, both update rules are nondecreasing in their incoming messages. In  \eqref{eq:52}, increasing any incoming $\bar{\mu}$-message can only increase, or leave unchanged, the maximum. For  \eqref{eq:53}, fix $l \in N(u) \setminus \{v\}$. Increasing an incoming message can only increase, or leave unchanged, the corresponding inner maximum. Thus, none of the candidate values over which the outer minimum is taken can decrease, and hence, the minimum cannot decrease.

In the first iteration, we have
\begin{align}
    \mu_{u \rightarrow v}^{(1)} &= \mu_{u \rightarrow v}^{(0)} = w_{uv}, \\
    \bar{\mu}_{u \rightarrow v}^{(1)} &\geq \bar{\mu}_{u \rightarrow v}^{(0)} = - \infty. 
\end{align}
Combining this with the fact that the updates are nondecreasing, induction yields 
\begin{align}
    \mu_{u \rightarrow v}^{(k+1)} \geq \mu_{u \rightarrow v}^{(k)}, \quad \text{and} \quad  \bar\mu_{u \rightarrow v}^{(k+1)} \geq \bar{\mu}_{u \rightarrow v}^{(k)}.
\end{align}
Hence, the message sequences $\big\{\mu_{u \rightarrow v}^{(k)}\big\}$ and $\big\{\bar{\mu}_{u \rightarrow v}^{(k)}\big\}$ are nondecreasing. Since the updates consist only of minimum and maximum operations, every message takes a value in the finite set $\{ - \infty\} \cup \{w_e: e \in E \}$. Therefore, each message sequence is nondecreasing and takes values in a finite set, thus, it must become constant after finitely many iterations. Since there are finitely many directed edges, all message sequences stabilize after finitely many iterations. In the computation tree interpretation, for each root edge, there exists a finite depth beyond which increasing the depth of the tree does not change the optimal bottleneck values obtained when the root edge is constrained to be included or excluded, on either side of the tree.

In the next lemma, we characterize the values of the limiting messages relative to $W^*$.

\begin{lemma} \label{lem:13}
    For any edge $(u,v) \in E$, the following hold:
    \begin{enumerate}
        \item[\textup{(i)}] if $(u,v) \in M^*$, then $\mu_{u \rightarrow v}^* = W^*$ and $\bar{\mu}^*_{u \rightarrow v} > W^*$,
        \item[\textup{(ii)}] if $(u,v) \notin M^*$, then $\mu_{u \rightarrow v}^* > W^*$ and $\bar{\mu}^*_{u \rightarrow v} = W^*$. 
    \end{enumerate}
\end{lemma}

\begin{Proof}
    We will repeatedly use the following alternating-path argument. Suppose that a tree matching $\Omega$ with bottleneck value at most $W^*$ and the tree matching $\Omega^*$ induced by $M^*$ disagree at an interior edge $(u',v')$ with arbitrarily many levels below it. Assume, without loss of generality, that $(u',v') \in \Omega^* \setminus \Omega$, and that $v'$ is a child of $u'$. Since $v'$ is a nonleaf vertex and is not matched to $u'$ in $\Omega$, it must be matched in $\Omega$ to one of its children, say $u_1$. Thus, $(v',u_1) \in \Omega$. Since $u_1$ is nonleaf and is already matched to $v'$ in $\Omega$, $\Omega^*$ must match it to one of its children, say $v_1$. Continuing in this manner gives the alternating path $(u',v'),\ (v',u_1),\ (u_1,v_1),\ (v_1,u_2), \ldots,$ whose edges alternate between $\Omega^*$ and $\Omega$. Because $(u',v')$ can be positioned arbitrarily far from the leaves, this path can be made arbitrarily long. Since the tree vertices are labeled by vertices of the finite graph $G$, some label must eventually repeat. The segment between two occurrences of the same label projects to an alternating cycle in $G$. Replacing the edges of $M^*$ on this cycle by the alternating edges yields a second perfect matching of $G$ with bottleneck value at most $W^*$, contradicting the uniqueness of $M^*$.

    First we show (i). Assume that $(u,v) \in M^*$. Since the messages have stabilized, we may choose $k$ arbitrarily large.  The optimal matching $M^*$ on $G$ then induces a tree matching $\Omega^*$ on the $u$-side of $T_k(u,v)$ that contains the root edge and has bottleneck value at most $W^*$. Hence, $\mu_{u \rightarrow v}^* \leq W^*$. Suppose that $\mu_{u \rightarrow v}^* < W^*$. Choose an edge $(u',v') \in M^*$ with $w_{u'v'} = W^*$. Since $k$ can be chosen arbitrarily large, we may consider a copy of $(u',v')$ with arbitrarily many levels below it. This edge belongs to $\Omega^*$ but cannot belong to a minimum-bottleneck tree matching $\Omega$ attaining $\mu_{u \rightarrow v}^*$, since every edge of $\Omega$ has weight strictly less than $W^*$. Thus, $\Omega$ and $\Omega^*$ disagree at this edge, and the alternating-path argument above gives a contradiction. Therefore, $\mu_{u \rightarrow v}^* = W^*$. 
    
    Next suppose that $\bar{\mu}_{u \rightarrow v}^* \leq W^*$. There exists a tree matching $\Omega$ on the $u$-side of $T_k(u,v)$ with bottleneck value at most $W^*$ that excludes the root edge, whereas $\Omega^*$ includes it. Thus, the two tree matchings disagree at the root edge and the same observation again yields a contradiction, therefore $\bar{\mu}_{u \rightarrow v}^* > W^*$.

    The proof of (ii) follows by the same arguments. Assume that $(u,v) \notin M^*$. The tree matching $\Omega^*$ induced by $M^*$ excludes the root edge of $T_k(u,v)$ and has bottleneck value at most $W^*$, therefore $\bar{\mu}_{u \rightarrow v}^* \leq W^*$. If the inequality were strict, the same argument using a sufficiently deep copy of an edge of $M^*$ with weight $W^*$ would yield a contradiction. Hence, $\bar{\mu}_{u \rightarrow v}^* = W^*$. Finally, if $\mu_{u \rightarrow v}^* \leq W^*$, a tree matching attaining this value would include the root edge, whereas $\Omega^*$ excludes it, and the alternating-path argument again gives a contradiction. Thus, $\mu_{u \rightarrow v}^*  > W^*$.  
\end{Proof}

Recall that, at convergence, we have
\begin{align}
    \bar{\mu}_{u \rightarrow v}^* &= \min_{l \in N(u) \setminus \{v\}}  \max\left\{ \mu_{l \rightarrow u}^*, \max_{r \in N(u) \setminus \{l, v\}} \bar{\mu}_{r \rightarrow u}^* \right\}, \label{eq:58}
\end{align}
and we want to show 
\begin{align}
    \bar{\mu}_{u \rightarrow v}^* &= \min_{l \in N(u) \setminus \{v\}} \mu_{l \rightarrow u}^*. \label{eq:59}
\end{align}

First, suppose that $(u,v) \in M^*$. Then, for every $l \in N(u) \setminus \{v\}$ and $r \in N(u) \setminus \{l,v \}$, both $(l,u)$ and $(r,u)$ are not in $M^*$. By Lemma~\ref{lem:13}, $\mu_{l \rightarrow u}^* > W^*$ and $  \bar{\mu}_{r \rightarrow u}^* = W^*$. Hence, $\max_{ r \in N(u) \setminus \{l,v\}} \bar{\mu}_{r \rightarrow u}^* = W^* < \mu_{l \rightarrow u}^*$, and thus the outer maximization in  \eqref{eq:58} is equal to $\mu_{l \rightarrow u}^*$.
Suppose now that $(u,v) \notin M^*$ and let $p(u)$ be the vertex matched to $u$ in $M^*$. Since $v \neq p(u)$, the choice $l = p(u)$ is available in the minimization in  \eqref{eq:58}. By Lemma~\ref{lem:13}, $\mu_{p(u) \rightarrow u}^* = W^*$. For every other $r \in N(u) \setminus \{ p(u),v\}$, the edge $(r,u) \notin M^*$, thus $\bar{\mu}_{r \rightarrow u}^* = W^*$. Therefore, for the term in  \eqref{eq:58} corresponding to $l = p(u)$, the outer maximization is equal to $W^*$. For every other choice $l \in N(u) \setminus \{v, p(u) \}$, the edge $(l,u) \notin M^*$, thus Lemma~\ref{lem:13} gives $\mu_{l \rightarrow u}^* > W^*$. Hence, for any $l \in N(u) \setminus \{v, p(u) \}$ the outer maximization is strictly greater than $W^*$. Therefore, the minimum in  \eqref{eq:58} is attained at $l= p(u)$ with value $W^*$. At the same time, $\min_{l \in N(u) \setminus \{v\}} \mu_{l \rightarrow u}^* = \mu_{p(u) \rightarrow u}^* = W^*$, thus \eqref{eq:59} follows, completing the proof of Proposition~\ref{prop:1}.

\bibliographystyle{unsrt}
\bibliography{references}

\end{document}